\newif\ifAnonymous
\newif\ifShort
\newif\ifFinal

\Finaltrue

\documentclass[a4paper,USenglish,cleveref,autoref,thm-restate,numberwithinsect,nameinlink]{lipics-v2021}

\newcommand{\s}{\sigma}

\usepackage[utf8]{inputenc}
\usepackage[normalem]{ulem}
\usepackage{amsmath}
\usepackage{amssymb}
\usepackage{amsthm}
\usepackage{etex}
\usepackage{enumerate}
\usepackage{dsfont}
\usepackage{thmtools}
\usepackage{mathtools}
\usepackage{graphicx}
\usepackage{multirow}
\usepackage[table]{xcolor}
\usepackage{tikz}
\usetikzlibrary{arrows.meta,graphs,decorations.pathmorphing}
\usepackage{placeins}
\usepackage{nicefrac}
\usepackage{tabularx}
\usepackage{algorithm2e}
\usepackage[T1]{fontenc}
\usepackage{etoolbox}
\usepackage{hyperref}
\usepackage{paralist}
\usepackage{booktabs}
\hypersetup{
	colorlinks,
	linkcolor={red!50!black},
	citecolor={blue!90!black!80},
	urlcolor={blue!80!black}
}
\usepackage{cleveref}

\usepackage{lineno}
\ifFinal
\usepackage[disable]{todonotes}
\else
\usepackage[notref, notcite]{showkeys}
\usepackage{todonotes}
\fi
\nolinenumbers

\newcommand{\appendixproofs}{}
\newcommand{\toappendix}[1]{\gappto{\appendixproofs}{#1}}
\toappendix{
	\renewcommand\thesection{A}
	\section{Appendix}
	\label{adx:proofs}
	\renewcommand\thesection{A.\arabic{section}}
	\setcounter{section}{0}
	In this appendix, we present proofs that were left out in the main part of the paper due to space constraint.
}

\NewDocumentCommand{\thmtoappendix}{m m +m +m +m O{} O{}}{
	\begin{#1}[$\bigstar$]
		\label{#2}
		#3
	\end{#1}
	\notblank{#4}{
		\ifblank{#7}{
			\begin{proof}
			}
			#4#6
			\ifblank{#7}{
			\end{proof}
		}
	}{}
	\toappendix{
		\section{Proof of~\Cref{#2}}
		\renewcommand\thetheorem{\ref{#2}}
		\renewcommand\theproposition{\ref{#2}}
		\begin{#1}
			#3
		\end{#1}
		\ifblank{#7}{
			\begin{proof}
			}
			#4#5
			\ifblank{#7}{
			\end{proof}
		}
	}
}

{\upshape\itshape}{\upshape\rmfamily}

{\upshape\itshape}{\upshape\rmfamily}
{\upshape\itshape}{\upshape\rmfamily}
\usepackage{multirow}

\newcommand{\kommentar}[1]{}
\newcommand{\Oh}{\ensuremath{\mathcal{O}}}

\newcommand{\proofpara}[1]{\smallskip
	
	\noindent\textit{#1.}}

\newcommand{\yes}{{\normalfont\texttt{yes}}\xspace}

\renewcommand{\P}{{\normalfont{P}}\xspace}
\newcommand{\NP}{{\normalfont{NP}}\xspace}

\newcommand{\FPT}{{\normalfont{FPT}}\xspace}

\usepackage[most]{tcolorbox}
\tcbset{
	problem definition/.style={
		enhanced,
		breakable,
		colback=white,
		colframe=black,
		coltitle=black,
		boxrule=0.6pt,
		arc=2mm,
		left=3mm,
		right=3mm,
		top=2mm,
		bottom=2mm,
		attach boxed title to top left={
			xshift=3mm,
			yshift*=-\tcboxedtitleheight/2
		},
		boxed title style={
			colback=white,
			colframe=black,
			boxrule=0.6pt,
			arc=0mm,
			boxsep=1mm,
			left=1mm,
			right=1mm,
			top=0mm,
			bottom=0mm
		},
		fonttitle=\bfseries,
		before skip=2mm,
		after skip=2mm
	}
}
\newcommand{\problemdef}[3]{%
	\begin{tcolorbox}[
		problem definition,
		title={\PROB{#1}}
		]
		\textbf{Input:} #2
		
		\textbf{Question:} #3
	\end{tcolorbox}%
}

\newcommand{\PROB}[1]{{{\normalfont\textsc{#1}}}\xspace}

\ifAnonymous

	\author{Anonymous Author(s)}
	{Anonymous Affiliation(s)}
	{}
	{}
	{}
	
	\authorrunning{Anonymous Author(s)}

\else

	\author{Manuel Lafond}
	{Université de Sherbrooke, Canada}
	{manuel.lafond@USherbrooke.ca}
	{}
	{Funded by the Discovery Grant from the Natural Sciences and Engineering Research Council of Canada - RGPIN-2026-06257}

	\author{Kaari Landry}
	{Université de Montréal, Canada}
	{kaari.landry@umontreal.ca}
	{https://orcid.org/0000-0003-3292-5633}
	{Funded by Natural Sciences and Engineering Research Council of Canada - RGPIN 4362-2024 and 2022-04322}

	\author{Jannik Schestag}
	{University of Bergen, Norway \and \url{www.JannikSchestag.eu}}
	{j.schestag@uib.no}
	{https://orcid.org/0000-0001-7767-2970}
	{Funded by ERC Advanced Grant, New Horizons of Parameterized Complexity (NewPC), Grant ID 101199930.}

	\author{Nadia Tahiri}
	{Université de Sherbrooke, Canada}
	{Nadia.Tahiri@USherbrooke.ca}
	{https://orcid.org/0000-0002-1818-208X}
	{Funded by the Discovery Grant of the Natural Sciences and Engineering Research Council of Canada (NSERC), RGPIN-2022-04322}
	
	\authorrunning{Lafond, Landry, Schestag, and Tahiri}
	\Copyright{Lafond, Landry, Schestag, and Tahiri}

\fi

\keywords{Parsimony, Orientation, Phylogenetic Networks, Fixed-Parameter Tractability}

\ccsdesc{Applied computing~Computational biology}
\ccsdesc{Theory of computation~Fixed-parameter tractability}

\hideLIPIcs

\ifShort
\crefname{theorem}{Thm.}{Thms.}
\crefname{lemma}{Lem.}{Lems.}
\crefname{corollary}{Cor.}{Cors.}
\crefname{observation}{Obs.}{Obs.}
\crefname{claim}{Clm.}{Clms.}
\crefname{section}{Sec.}{Secs.}
\crefname{figure}{Fig.}{Figs.}
\fi

\newcommand{\appendixstar}{\ensuremath{\textcolor{red}{\bigstar}}\xspace}

\usetikzlibrary{shadows}

\newcommand{\todos}[2][]{\todo[#1,color=red!25!green!50]{JS: #2}}

\newcommand{\ml}[2][]{\todo[#1,color=blue!50]{ML: #2}}
\newcommand{\kl}[2][]{\todo[#1,color=teal!50]{KL: #2}}
\newcommand{\nt}[2][]{\todo[#1,color=purple!50]{NT: #2}}

\usepackage{hyphenat}
\title{From Undirected Phylogenetic Networks to Parsimonious Evolutionary Histories}

\titlerunning{Finding Parsimonious Network Orientations}

\begin{document}

\maketitle

\begin{abstract}
Phylogenetic networks represent complex evolutionary histories involving events such as hybridization and horizontal gene transfer. Such networks are, in principle, directed acyclic graphs, but several reconstruction methods leave some or all of their edges unoriented. We study parsimony as a criterion for choosing an orientation of an undirected phylogenetic network whose leaves carry a binary character. Motivated by Dollo parsimony, we seek an acyclic orientation and an extension of the leaf states that explain the character, using exactly one gain and at most $\ell$ losses. We distinguish hardwired and softwired interpretations of gains and losses, allowing these to be combined independently.

We establish a complexity dichotomy between all such combinations of costs. For every combination involving softwired gains or softwired losses, the problem is NP-hard even when no losses are allowed and exactly one leaf has state~$0$. In particular, these variants are para-NP-hard when parameterizing by $\ell$. When gains and losses are hardwired, the problem remains NP-hard when~$\ell$ is part of the input, but it is fixed-parameter tractable in $\ell$. Specifically, we give an algorithm that constructs a solution in $\mathcal{O}(4^\ell \ell n)$ time, where $n$ is the number of vertices. Finally, for all four variants, we give a fixed-parameter algorithm parameterized by the network level $k$, running in~$\Oh(64^k\cdot n^4)$ time.
Altogether, our results establish a clear boundary of tractability for the orientability of
networks based on parsimony.
\end{abstract}

\paragraph*{Declaration on use of AI.} 
Generative AI assisted the research of \Cref{thm:steiner-one-gain-hardness,thm:hw-single-gain-fpt}, but was not involved in the remaining results, nor in designing the research question.
Generative AI was further used to support the writing; the authors rewrote all sections written by AI to make them readable for human readers.
The authors take full responsibility for the correctness and the presentation of these results.

\ifShort
\else
\bigskip

\fi

\clearpage

\section{Introduction}

Phylogenetic networks are widely used in biology to represent evolutionary histories that cannot be described by traditional phylogenetic trees, particularly when reticulate events such as hybridization, horizontal gene transfer, and recombination occur. 
To interpret these networks biologically, their edges must be oriented so that the directed graph is acyclic and has a unique root. 
However, it is challenging to infer a fully directed phylogenetic network from biological data. The information used for inference can often recover the topological structure of the network, but provably cannot identify the root location. Methods such as SNaQ \cite{solislemus2016inferring} and Squirrel \cite{holtgrefe2025squirrel} therefore infer semi-directed networks, in which only the direction of edges into hybrids is known. Other approaches construct fully undirected networks. For example, reticulogram methods in T-REX \cite{boc2012trex,makarenkov2004reticulated} infer undirected networks from distance matrices, while other combinatorial methods use quartets \cite{gambette2012quartets} or split systems \cite{gambette2017uprooted}.



When given an undirected network, one then has to find a way to orient the network to obtain a valid evolutionary scenario, according to some criteria. 
It is not yet clear what such criteria should be.
The most recent attempts focused on finding the ``simplest'' oriented version of the network, for example, by asking to orient the graph into a tree-child network or an orchard network~\cite{dempsey2024wild,garvardt2023finding,huber2024orienting,urata2024orientability}. Fixed-parameter algorithms in the \emph{level} of the network were given for some of these problems in~\cite{huber2024orienting}, and these approaches were recently improved by Schestag and Zeh~\cite{schestag2026orienting} using network generators.
In addition to most variants being NP-hard, the drawback of these approaches is that there is no reason to believe that all undirected networks in practice can be oriented into a simple structure---and when this is not possible, we are still left with the question of finding a ``good'' orientation.

This is why we turn to \emph{parsimony}, a concept that has been widely used in phylogenetics for decades. Maximum parsimony provides a natural criterion for evaluating evolutionary explanations based on observed character states. Given a network and a labelling of its leaves, the objective is to assign states to the internal vertices so as to minimize the number of state changes. 
Parsimony has been studied from a wide range of viewpoints, including applications in genomic epidemiology~\cite{TurakhiaEtAl2021}, exact tree-search algorithms~\cite{HendyPenny1982}, local-search approaches~\cite{komusiewicz2023complexity}, and approximation algorithms~\cite{frohn20252}.
In this work, we propose to use parsimony as the criterion for the best possible orientation, taking advantage of the fact that it is widely accepted by practitioners in bioinformatics and that any undirected network has a well-defined set of ``good'' orientations (unlike the aforementioned simplicity criteria).  Let us also mention that the complexity of orienting for parsimony was posed as an open question in~\cite{schestag2026orienting}.

On trees, ordinary parsimony counts the edges whose endpoints have different states and can be computed in polynomial time~\cite{fitch1971toward,sankoff1975minimal}.
On phylogenetic networks, however, the cost depends on how changes are counted at reticulation vertices, that is, vertices with several incoming edges. 
In the \emph{hardwired} setting, 
every edge whose endpoints have different states contributes to the cost. In the \emph{softwired} setting, only vertices whose state is not acquired from any parent contribute to the cost~\cite{fischer2015computing,scornavacca2022treewidth}.
On fully directed networks, Fischer et al.~\cite{fischer2015computing} showed that the hardwired cost is computable in polynomial time for binary characters and NP-hard otherwise, 
whereas the softwired cost is NP-hard even for binary characters. 

Gains and losses need not have the same importance when evaluating an evolutionary explanation, for instance when independent acquisitions of the same character in different lineages are less plausible than repeated losses. This idea is captured by \emph{Dollo parsimony}, where a character originates once, but may subsequently be lost multiple times~\cite{farris1977dollo}. This assumption excludes convergent or parallel acquisition and has been used, for example, to reconstruct ancestral gene content~\cite{sakarya2008reconstructing} or cancer phylogenies~\cite{elkebir2018sphyr}. The more specific \emph{Dollo-$\ell$} model admits at most one gain and at most $\ell$ losses~\cite{bouckaert2021dollo}. We therefore distinguish gains from losses in our study of parsimonious orientations, allowing them to be counted differently and focusing on single-gain cases. In addition to its biological motivation, the single-gain case is also informative about the complexity of the broader parsimony problem, as most of our hardness results transfer to general parsimony.

\vspace{2mm}

\noindent 
\textbf{Our contributions.}
We introduce the problem of deciding whether an undirected binary phylogenetic network with 0 (absence) and 1 (presence) leaf states admits a rooted orientation and an extension of those states with exactly one gain and at most $\ell$ losses. Gains and losses can be counted independently as hardwired or softwired. We establish a parameterized complexity dichotomy with respect to the number of losses $\ell$, summarized in \Cref{tab:results}. Every combination involving softwired gains or losses is NP-hard even when $\ell=0$ and exactly one leaf has state~0, and these cases are therefore para-\NP-hard parameterized by $\ell$.
In contrast, the fully hardwired variant is fixed-parameter tractable in $\ell$, despite remaining \NP-hard when $\ell$ is part of the input.
Along the way, we also show that deciding whether a network admits an orientation containing a prescribed hardwired or softwired cluster is NP-hard. Clusters encode groups of taxa descending from a common ancestor in a rooted tree, and representing conflicting clusters is an established approach to network reconstruction~\cite{van2010phylogenetic}. 

For the fully hardwired variant, we give an algorithm based on important cuts~\cite{Marx2006} that solves the problem in $\Oh(4^\ell \ell n)$ time, where $n$ is the number of vertices. Finally, for softwired gains and losses,
 we obtain an $\Oh(64^k\cdot n^4)$ -time algorithm, establishing fixed-parameter tractability with respect to the network level~$k$.

\definecolor{Hard}{HTML}{C84A54}
\definecolor{Mid}{HTML}{E59B34}
\definecolor{Easy}{HTML}{2F8F68}
\begin{table}[t]
	\caption{
    \looseness=-1
    Complexity of explaining a character on a network with a single gain and a restricted number of losses, by gain type (rows) and allowed losses (columns). The coloring indicates complexity: \NP-hard for $0$ losses (red), \NP-hard but fixed-parameter tractable in~$\ell$ (orange), and polynomial-time solvable (green). A column for $\ell$ softwired losses is omitted, as all variants are NP-hard already for $\ell = 0$.}
	\label{tab:results}
	\centering
	\resizebox{0.95\textwidth}{!}{
		\begin{tabular}{c|ccc}
			& $0$ softwired losses & $0$ hardwired losses & $\ell$\nt{$\ell$} hardwired losses\\
			\hline
			$1$ softwired gain &
			\cellcolor{Hard!12}\NP-hard (\Cref{thm:parsimony-hardness}) &
			\cellcolor{Hard!12}\NP-hard (\Cref{cor:swhw/hwsw-hardness}) &
			\cellcolor{Hard!12}\NP-hard for $\ell=0$ (\Cref{cor:swhw/hwsw-hardness})\\
			$1$ hardwired gain &
			\cellcolor{Hard!12}\NP-hard (\Cref{cor:swhw/hwsw-hardness}) &
			\cellcolor{Easy!12}in \P (\Cref{thm:hw-single-gain-fpt}) &
			\cellcolor{Mid!12}\shortstack[c]{\NP-hard (\Cref{thm:steiner-one-gain-hardness}),\\\FPT in~$\ell$ (\Cref{thm:hw-single-gain-fpt})}\\
		\end{tabular}
	}
\end{table}

\section{Preliminaries}
\label{sec:prelims}


We write~$[n]:=\{1,\ldots,n\}$, and~$[n]_0:=\{0,\ldots,n\}$ for any integer~$n$.
For a Boolean expression~$\phi$, the Iverson bracket~$[\phi]$ is~$1$ if~$\phi$ is true and~$0$ otherwise.
For a directed graph~$D$ and a vertex~$v$, let $d_D^-(v)$ and $d_D^+(v)$ denote the indegree and outdegree of~$v$.
\nt{I think almost the few sentences could be commented out.}

\subparagraph*{Phylogenetic networks.}
A \emph{rooted phylogenetic network} on a set~$X$ of taxa is a directed\kl{because rooting and orienting are treated as seperate steps the fact that here "rooted" refers to both causes me some problems. does this happen in other sections?} acyclic graph~$D$ without parallel arcs that has a unique vertex~$\rho$ of indegree~$0$, called the \emph{root}, and whose vertices of outdegree~$0$, called the \emph{leaves}, have indegree~$1$ and are bijectively labelled by the elements of~$X$.
No vertex has indegree~$1$ and outdegree~$1$. 
A vertex of indegree at least~$2$ is a \emph{reticulation}, while every other non-root internal vertex is a \emph{tree vertex}. Arcs incoming at a reticulation are called \emph{reticulation arcs}.
A network is \emph{binary} if the root has outdegree~$2$ and every other non-leaf vertex has degree~3 in the underlying undirected graph.

An \emph{undirected phylogenetic network} on~$X$ is a connected simple graph without degree~2 vertices, whose degree-$1$ vertices (its \emph{leaves}) are bijectively labelled by the elements of~$X$. 
It is \emph{binary} if every vertex has degree~$1$ or~$3$. 

\looseness=-1
\emph{Rooting} an undirected network~$N$ consists of subdividing an edge~$e_\rho$ with a new vertex~$\rho$, which becomes the root.
The edge~$e_\rho$ is called the \emph{root edge}.
An \emph{orientation} of~$N$ is obtained by rooting~$N$ and orienting its edges so that the resulting digraph is a rooted phylogenetic network.
\emph{Planting} a rooted network~$N$ adds a new vertex~$\rho'$ of outdegree~$1$, whose out-neighbor is the current root~$\rho$.
The root of the planted network is~$\rho'$, and the arc~$\rho' \rho$ is called the \emph{planting arc}. 
The arc set of a rooted phylogenetic network $D$ is $A(D)$ and its vertex set is $V(D)$.
The edge set of an undirected phylogenetic network $N$ is $E(N)$ and its vertex set is $V(N)$.
The subgraph of some graph $G$ induced on some vertex set $V'\subseteq V(G)$ is denoted by $G[V']$. 

An \emph{edge-biconnected component} (hereafter \emph{component}) is a maximal subgraph that remains connected after the removal of any single edge.
Components of a network are vertex disjoint.
We refer to an edge whose removal disconnects a graph as a \emph{cut-edge} (sometimes called a bridge).
A cut-edge is \emph{trivial} when it is adjacent to a leaf. 
A \emph{blob} of a network is obtained from an edge-biconnected component by adding a leaf-child to every vertex with an outgoing cut-edge in the original network.



\looseness=-1
\subparagraph*{Characters and extensions.}
A \emph{binary character} on~$X$ is a map~$\chi\colon X\to\{0,1\}$, where state~$0$ represents absence and state~$1$ represents presence.
An \emph{extension} of~$\chi$ to the network~$D$ is a map~$\tau\colon V(D)\to\{0,1\}$ such that $\tau(x)=\chi(x)$ for each~$x\in X$ and $\tau(\rho)=0$, for the root~$\rho$.
We call the pair~$(D,\tau)$ a \emph{labelled orientation} of~$(D,\chi)$.
Let $X_i := \chi^{-1}(i)$ for $i\in\{0,1\}$ denote the set of leaves with label~$i$.
We assume~$X_0$ and~$X_1$ to be disjoint and non-empty.

\looseness=-1
Let~$(D,\tau)$ be a labelled orientation.
An arc~$uv \in A(D)$ is a \emph{hardwired gain} if~$\tau(u) = 0$ and~$\tau(v) = 1$.
An arc~$uv \in A(D)$ is a \emph{hardwired loss} if~$\tau(u) = 1$ and~$\tau(v) = 0$.
%

The softwired interpretation allows us to choose, for each reticulation, the parent from which its state is inherited.
Consequently, a change at a vertex is charged only if every parent has another state.
A vertex~$v \in V(D)$ is a \emph{softwired gain} if~$\tau(v) = 1$ and all parents of~$v$ have state~0.
A vertex~$v \in V(D)$ is a \emph{softwired loss} if~$\tau(v) = 0$ and all parents of~$v$ have state~1.
The number of hardwired and softwired gains and losses are~$g_D^{\mathsf{type}}(\tau)$ and~$\ell_D^{\mathsf{type}}(\tau)$, $\mathsf{type} \in \{\mathsf{hard},\mathsf{soft}\}$, respectively.

\ifShort 

\else 
A \emph{switching} of~$D$ retains exactly one incoming arc at every reticulation and deletes the other incoming arcs.
After the usual removal of unlabelled dead ends and suppression of degree-two vertices, a switching yields a rooted phylogenetic tree displayed by~$D$.
We denote the set of displayed trees by~$\mathcal T(D)$.
For a fixed extension, the softwired events are exactly the changes that cannot be avoided by selecting a suitable incoming arc at each reticulation.
\fi

\subparagraph*{Parsimony orientation.}
Fix $W_1,W_2\in\{\mathsf{hard},\mathsf{soft}\}$, where~$W_1$ and $W_2$ specify how gains and losses are counted, respectively.
The four choices of~$(W_1,W_2)$ define four problem variants.


The main problem studied in this paper allows exactly one gain and asks for a labelled orientation with a bounded number of losses.
We introduce the planting edge of a network to ensure there is always an element on which a gain can occur, even when an (unplanted) network might otherwise admit a scenario with no gains.\todos{Should we write "An undirected binary planted phylogenetic network~$N$ on~$X$" in the problem description, then?}\ml{it's not planted before it gets rooted.}
\ml{Prelims use $N$ for undirected, later we use $G$ JS: Well and $D$ and $H$ and everything else. I do not mind too much, but it would be nice to consolidate for the journal version.}

\problemdef
{One-Gain $W_1$-$W_2$-Parsimony Orientation}
{An undirected binary phylogenetic network~$N$ on~$X$, a binary character~$\chi\colon X\to\{0,1\}$, and a nonnegative integer~$\ell$.}
{Are there an orientation~$D$ of~$N$ and an extension~$\tau$ of~$\chi$ such that $g_D^{W_1}(\tau)=1$ and $\ell_D^{W_2}(\tau)\leq \ell$?}


\paragraph*{Relevant previous work.}

We briefly recall the orientation condition of Bulteau, Weller, and Zhang~\cite{BulteauWellerZhang2023}.
A \emph{root-forcing component} is a leafless component with exactly one incident cut-edge, and a graph is \emph{proper} if it does not contain such a component.

\begin{theorem}[\cite{BulteauWellerZhang2023}]
	\label{lem:hw-bwz-rooted-orientation}
	Let~$H$ be a proper connected graph with a designated vertex~$r$, where every vertex other than~$r$ has degree at most three and at least one leaf other than~$r$ exists.
	An acyclic orientation of~$H$ into a phylogenetic network with~$r$ as its unique root can be computed in~$\Oh(|V(H)|)$ time.
	In a binary network with a unique root-forcing component~$C$, the root edge can instead be chosen inside~$C$ and its incident cut-edge directed away from~$C$.
	No graph with two distinct root-forcing components admits an orientation.
\end{theorem}

\looseness=-1
This theorem follows from the construction of Bulteau, Weller, and Zhang~\cite{BulteauWellerZhang2023}.
Just as in our paper, Bulteau, Weller, and Zhang consider subdividing an edge to introduce a root.
However, their construction allows this slightly stronger result which we need in this paper.

\paragraph*{Preliminary Observations.}

\begin{observation}
	\label{obs:single-gain-connected}
	Let~$D$ be a rooted phylogenetic network with root~$\rho$, and let~$\tau\colon V(D)\to\{0,1\}$ satisfy~$\tau(\rho)=0$.
    Let~$S=\{v\in V(D)\setminus\{\rho\} : \tau(v)=1\}$ be the set of non-root vertices assigned state~1.
    If~$g_D^{\mathsf{hard}}(\tau)=1$ or~$g_D^{\mathsf{soft}}(\tau)=1$, then~$D[S]$ has a unique source from which every vertex of~$S$ is reachable.
    In particular, the vertices of~$S$ induce a connected subgraph of the underlying undirected graph.
\end{observation}

\begin{proof}
	Every source of~$D[S]$ has only state-0 parents in~$D$ and therefore contributes one softwired gain and at least one hardwired gain.
	Since~$S$ is nonempty, the finite acyclic digraph~$D[S]$ has at least one source, and the assumed gain count forces this source to be unique.
	Every vertex of a finite acyclic digraph is reachable from a source, proving the reachability and connectivity assertions.
\end{proof}

\ifShort
\begin{lemma}[\appendixstar]
\else
\begin{lemma}
\fi
	\label{lem:zero-loss-parsimony-equivalence}
	Let~$G$ be a binary undirected phylogenetic network with a binary character~$\chi$, $X_0$ and~$X_1$ both non-empty.
	The following statements are equivalent.
	\ifShort
	\begin{inparaenum}
	\else
	\begin{enumerate}
	\fi
		\label{enum:zero-loss-parsimony-equivalence}
		\item \label{item:zero-loss-soft-soft} There is an orientation of~$G$ and an extension of~$\chi$ with one softwired gain and no softwired loss.
		\item \label{item:zero-loss-hard-soft} There is an orientation of~$G$ and an extension of~$\chi$ with one hardwired gain and no softwired loss.
		\item \label{item:zero-loss-soft-hard} There is an orientation of~$G$ and an extension of~$\chi$ with one softwired gain and no hardwired loss.
	\ifShort
	\end{inparaenum}
	\else
	\end{enumerate}
	\fi
	The equivalence also holds when the root edge is prescribed.
\end{lemma}

\ifShort
\else
\begin{proof}
	For every extension, we have~$1\leq g_D^{\mathsf{soft}}(\tau)\leq g_D^{\mathsf{hard}}(\tau)$ and~$0\leq\ell_D^{\mathsf{soft}}(\tau)\leq\ell_D^{\mathsf{hard}}(\tau)$.
	Thus both Statements~\ref{item:zero-loss-hard-soft} and~\ref{item:zero-loss-soft-hard} imply Statement~\ref{item:zero-loss-soft-soft}.
	
	For the converse implications, fix an orientation~$D$ and an extension~$\tau$ with a single softwired gain and no softwired losses.
	Let~$H$ be its underlying undirected graph, including the subdividing root~$\rho$.
	Write~$X_i:=\chi^{-1}(i)$ for~$i\in\{0,1\}$.
	If~$X_1$ consists of a single leaf, assigning state~$1$ only to that leaf in~$D$ gives one hardwired gain and no hardwired loss, so assume~$|X_1|\geq2$.
	
	Define~$Z:=\tau^{-1}(0)$ and~$S:=\tau^{-1}(1)$.
	Let~$\rho_1$ be the source of~$S$.
	The sets~$Z$ and~$S$ both induce connected subgraphs of~$H$.
	For~$S$, this follows from~\Cref{obs:single-gain-connected}; for~$Z$, every vertex other than~$\rho$ has a state-0 parent because there is no softwired loss.
	By \Cref{lem:hw-bwz-rooted-orientation}, $H$ is proper or has at most one root-forcing component, which contains the root.
	\begin{claim}
		We may assume that~$H[Z]$ is proper.
		Further, if~$H$ is proper, then we may assume that~$H[S]$ is proper.
	\end{claim}
	\begin{claimproof}
		If~$H[Z]$ is proper, nothing remains to show.
		If~$H[Z]$ is not already proper, then let~$Q$ be a set of vertices in a leafless component of~$H[Z]$ connected to the rest~$H[Z]$ by a cut-edge~$\{v,w\}$, $w \in Q$.
		We show that it is safe to switch the state of~$Q$ to~0 and then the claim follows.
		
		If~$\rho_1 \in Q$, then we may consider~$v$ as the new root of the~1-region.
		Because~$Q$ is connected to the~1-region by a cut-edge, no losses are introduced.
		The unique gain is now at~$v$ and not anymore at~$\rho_1$.
		
		If~$\rho_1 \notin Q$, then we need to be a bit more careful.
		If $w$ has an incoming edge from a state-0-vertex, then we just change the state of all vertices in~$Q$ as before.
		Because~$w$ already has an incoming edge from a state-0-vertex, it does not introduce a loss and because~$\{v,w\}$ is a cut-edge in~$H[Z]$, it does not introduce a gain.
		
		If $w$ has no incoming edge from a state-0-vertex---for example because of two outgoing edges---just changing the state of all~$Q$-vertices introduces a loss at~$w$, as its only parent is~$v$, a state~1-vertex.
		We therefore also need to change the orientation.
		All edges leaving~$Q$ introduce a hardwired loss, but not a softwired loss, so there are neighbors of vertices in~$Q$ that are not in~$Z$.
		Let~$u$ be the neighbor of~$Q$ appearing earliest in a topological ordering of~$H$ and let~$u' \in Q$ be its neighbor.
		Because there is no softwired loss, $u$ has a state~0-parent, so changing the direction of~$\{u,u'\}$ to~$uu'$ does not make~$u$ a source.
		We consider a copy of the graph~$H[Q \cup \{u\}]$ and attach a leaf-neighbor to each vertex~$z \in Q$, $z \neq u'$, with an outgoing edge leaving~$Q$.
		The resulting graph has degree-2 vertices at all vertices with an incoming edge from outside~$Q$, especially at~$w$.
		Apply~\Cref{lem:hw-bwz-rooted-orientation} to find an orientation for this graph with root~$u$.
		We change the orientation of edges in~$H$ accordingly.
		The graph is acyclic because~$u$ was selected as the neighbor appearing first in a topological order---and it is irrelevant whether~$v$ has an earlier order.
		The degree-constraints of all vertices are satisfied by~\Cref{lem:hw-bwz-rooted-orientation}.
		The resulting graph now has no loss on~$w$, because~$w$ has an incoming edge from a vertex of state~0.
		We do not introduce gains or losses.
		
		Any component~$Q$ of~$H[S]$ that is connected by a cut-edge that is not also a component of~$H$ has to introduce a gain or a loss.
		As the latter is impossible, it has to be the only possible gain.
		We can thus change the state of vertices in~$Q$ to~1 without introducing losses and changing only the position of the unique gain.
	\end{claimproof}
	A consequence of this is that every vertex~$v$\nt{$v\in V(H)$?}, $v \neq \rho_1$, has at most one neighbour with a different state.
	
	By \Cref{lem:hw-bwz-rooted-orientation}, $H[Z]$ and~$H[S]$ admit an orientation, each.
	As~$Z$ and~$S$ are vertex-disjoint, we can add these two orientations together to obtain a partial orientation of~$H$.
	
	Now, to obtain an orientation with one softwired gain and no hardwired losses, we orient all edges between $Z$ and~$S$ in the direction of~$S$.
	As~$H[S]$ is connected and has an orientation, every vertex~$v \in S$, $v \neq w$ has at least one incoming edge from~$S$.
	Therefore, the orientation has only one softwired gain on~$\rho_1$.
	As there are no edges from state~1 to state~0 vertices, there is no hardwired loss.
	
	Finally, let~$z_1$ and~$z_2$ be the two neighbours of~$\rho_1$ in~$Z$.
	Let~$\sigma_R$ be a topological order of~$H[R]$ for~$R \in \{Z,S\}$.
	Without loss of generality, let~$z_1$ come before~$z_2$ in~$\sigma_Z$.
	To obtain an orientation with one hardwired gain and no softwired losses, we orient $\{z_1,\rho_1\}$ to~$\rho_1$ and all other edges between $S$ and~$Z$ in the direction of~$Z$.
	The orientation has a single arc $z_1 \rho_1$ from state~0 to state~1 and so a single hardwired gain.
	Further, as each vertex in~$S$, other than the root, has a parent in~$S$, there is no softwired loss.
	Because there is no edge from~$Z$ to~$S$, other than~$z_1 \rho_1$, we can insert~$\sigma_S$ right after~$z_1$ in~$\sigma_Z$ to obtain a topological order of~$H$.
	As~$H[Z]$ and~$H[S]$ are each oriented into a phylogenetic network, this suffices to see that the orientation makes~$H$ a phylogenetic network.
\end{proof}
\fi


\section{NP-hardness of orienting binary unrooted networks}
\label{sec:hardness}

\looseness=-1
We first show that \textsc{One-Gain $\mathsf{soft}$-$\mathsf{soft}$-Parsimony Orientation} is \NP-hard, even if we ask for $\ell=0$ losses.
This hardness transfers to the two other combinations of costs stated in \Cref{lem:zero-loss-parsimony-equivalence}.
We then show in~\Cref{sec:hardness-hardwired} that the problem is also \NP-hard when we consider hardwired gains and losses; which is maybe the most surprising result, since computing an optimal hardwired parsimony extension on directed networks can be done in polynomial time~\cite{fischer2015computing}.

\subsection{NP-hardness of orienting into softwired gains and losses}
\label{sec:hardness-softwired}

For a single softwired gain and no losses, our construction is inspired by those in~\cite{bentert2025parameterized,kern2022disjoint}, whose authors study the problem of finding two disjoint connected subgraphs that contain two prescribed sets of vertices.


\ifShort
\begin{theorem}[\appendixstar]
\else
\begin{theorem}
\fi
	\label{thm:parsimony-hardness}
	\textsc{One-Gain $\mathsf{soft}$-$\mathsf{soft}$-Parsimony Orientation} is \NP-hard even when exactly one leaf has state $0$ and $\ell = 0$, i.e., no losses are permitted.
\end{theorem}

\ifShort
\else
\begin{proof}
	\proofpara{Intuition}
	We show the hardness by a reduction from~\textsc{3-SAT}.
	We introduce a main body of the graph to have two parallel paths for each variable.
	We can concatenate these paths together and add the only 0-leaf at the end.
	This forces one path for each variable to retain state~0.
	We add clause gadgets that enforce that each clause receives an incoming edge from a state-1 literal-path.
	In the graph, a feasible choice of which of the two variable paths receives state~1 is equivalent to a satisfying assignment.
	
	\proofpara{Construction}
	We reduce from \textsc{3-SAT}.
	Let $\phi$ be an instance of \textsc{3-SAT} with variables~$x_1,\ldots,x_n$ and clauses $C_1,\ldots,C_m$.
	For each literal $L \in \{x_1, \ldots, x_n, \bar x_1, \ldots, \bar x_n\}$, let~$c(L)$ denote the number of clauses that $L$ occurs in.
	We may assume that no clause contains the same literal twice.
	
	\begin{figure}[t]
		\centering
		\resizebox{\linewidth}{!}{
\begin{tikzpicture}[x=1cm,y=1cm,line cap=round,line join=round,font=\small,
  vertex/.style={circle,fill=black,inner sep=0pt,minimum size=3.2pt},
  state/.style={circle,fill=white,draw=white,inner sep=0pt,minimum size=9pt,font=\scriptsize},
  wire/.style={draw=teal!65!black,preaction={draw=white,line width=2pt}}]
\draw[] (0,0) -- (0.617,0);
\draw[] (0,0) -- (0.679,0.69);
\draw[] (0,0) -- (0.679,-0.69);
\draw[] (0.617,0) -- (0.679,0.69);
\draw[] (0.617,0) -- (0.679,-0.69);
\draw[] (0.679,0.69) -- (1.18,0);
\draw[] (0.679,-0.69) -- (1.18,0);
\draw[] (1.18,0) -- (1.67,0);
\node[inner sep=0pt] at (0.54,1.18) {$R$};
\draw[] (2.31,0.72) -- (2.676,0.72);
\draw[densely dotted] (2.676,0.72) -- (3.284,0.72);
\draw[] (3.284,0.72) -- (3.65,0.72);
\draw[] (6.48,0.72) -- (6.846,0.72);
\draw[densely dotted] (6.846,0.72) -- (7.454,0.72);
\draw[] (7.454,0.72) -- (7.82,0.72);
\draw[] (10.72,0.72) -- (11.086,0.72);
\draw[densely dotted] (11.086,0.72) -- (11.694,0.72);
\draw[] (11.694,0.72) -- (12.06,0.72);
\draw[] (1.67,0) -- (2.31,0.72);
\draw[] (4.42,0.72) -- (5.14,0.72);
\draw[] (4.42,0.72) -- (5.14,-0.72);
\draw[] (9.1,0.72) -- (9.94,0.72);
\draw[] (9.1,0.72) -- (9.94,-0.72);
\draw[] (3.65,0.72) -- (4.42,0.72);
\draw[] (5.14,0.72) -- (5.519,0.72);
\draw[densely dotted] (5.519,0.72) -- (6.138,0.72);
\draw[] (6.138,0.72) -- (6.48,0.72);
\draw[] (7.82,0.72) -- (8.254,0.72);
\draw[densely dotted] (8.254,0.72) -- (8.77,0.72);
\draw[] (8.77,0.72) -- (9.1,0.72);
\draw[] (9.94,0.72) -- (10.72,0.72);
\draw[] (12.06,0.72) -- (12.77,0);
\draw[] (2.31,-0.72) -- (2.676,-0.72);
\draw[densely dotted] (2.676,-0.72) -- (3.284,-0.72);
\draw[] (3.284,-0.72) -- (3.65,-0.72);
\draw[] (6.48,-0.72) -- (6.846,-0.72);
\draw[densely dotted] (6.846,-0.72) -- (7.454,-0.72);
\draw[] (7.454,-0.72) -- (7.82,-0.72);
\draw[] (10.72,-0.72) -- (11.086,-0.72);
\draw[densely dotted] (11.086,-0.72) -- (11.694,-0.72);
\draw[] (11.694,-0.72) -- (12.06,-0.72);
\draw[] (1.67,0) -- (2.31,-0.72);
\draw[] (4.42,-0.72) -- (5.14,-0.72);
\draw[] (4.42,-0.72) -- (5.14,0.72);
\draw[] (9.1,-0.72) -- (9.94,-0.72);
\draw[] (9.1,-0.72) -- (9.94,0.72);
\draw[] (3.65,-0.72) -- (4.42,-0.72);
\draw[] (5.14,-0.72) -- (5.519,-0.72);
\draw[densely dotted] (5.519,-0.72) -- (6.138,-0.72);
\draw[] (6.138,-0.72) -- (6.48,-0.72);
\draw[] (7.82,-0.72) -- (8.254,-0.72);
\draw[densely dotted] (8.254,-0.72) -- (8.77,-0.72);
\draw[] (8.77,-0.72) -- (9.1,-0.72);
\draw[] (9.94,-0.72) -- (10.72,-0.72);
\draw[] (12.06,-0.72) -- (12.77,0);
\draw[] (12.77,0) -- (13.47,0);
\draw[wire] (2.31,0.72) .. controls (1.534,-1.15) and (2.493,-1.82) .. (3.079,-3);
\draw[wire] (6.48,-0.72) .. controls (6.384,-1.8) and (4.681,-1.62) .. (4.42,-3);
\draw[wire] (10.72,-0.72) .. controls (10.149,-2.15) and (6.117,-1.65) .. (5.498,-3);
\draw[wire] (3.65,-0.72) .. controls (4.886,-2.5) and (7.08,-1.35) .. (7.979,-3);
\draw[wire] (7.82,0.72) .. controls (8.375,-0.74) and (8.759,-1.72) .. (8.924,-3);
\draw[wire] (12.06,0.72) .. controls (13.582,-1.07) and (10.94,-1.92) .. (10.175,-3);
\draw[] (2.679,-3.62) -- (3.079,-3) -- (4.42,-3) -- (5.498,-3) -- (5.898,-3.62);
\node[vertex] at (3.079,-3) {};
\node[inner sep=0pt] at (3.328,-3.31) {$c_{j,l_1}$};
\node[vertex] at (4.42,-3) {};
\node[inner sep=0pt] at (4.42,-3.31) {$c_{j,l_2}$};
\node[vertex] at (5.498,-3) {};
\node[inner sep=0pt] at (5.316,-3.31) {$c_{j,l_3}$};
\node[state,label=left:$c_{j}^{1}$] (Onell) at (2.679,-3.62) {1};
\node[state,label=right:$c_{j}^{2}$] (Onelr) at (5.898,-3.62) {1};
\draw[] (7.579,-3.62) -- (7.979,-3) -- (8.924,-3) -- (10.175,-3) -- (10.575,-3.62);
\node[vertex] at (7.979,-3) {};
\node[inner sep=0pt] at (7.4,-3) {$c_{j',l'_1}$};
\node[vertex] at (8.924,-3) {};
\node[inner sep=0pt] at (8.924,-3.31) {$c_{j',l'_2}$};
\node[vertex] at (10.175,-3) {};
\node[inner sep=0pt] at (9.959,-3.31) {$c_{j',l'_3}$};
\node[state,label=left:$c_{j'}^{1}$] (Onerl) at (7.579,-3.62) {1};
\node[state,label=right:$c_{j'}^{2}$] (Onerr) at (10.575,-3.62) {1};
\node[vertex] at (0,0) {};
\node[vertex] at (0.617,0) {};
\node[vertex] at (0.679,0.69) {};
\node[vertex] at (0.679,-0.69) {};
\node[vertex] at (1.18,0) {};
\node[vertex] at (1.67,0) {};
\node[vertex] at (12.77,0) {};
\node[vertex] at (2.31,0.72) {};
\node[vertex] at (3.65,0.72) {};
\node[vertex] at (6.48,0.72) {};
\node[vertex] at (7.82,0.72) {};
\node[vertex] at (10.72,0.72) {};
\node[vertex] at (12.06,0.72) {};
\node[vertex] at (4.42,0.72) {};
\node[vertex] at (5.14,0.72) {};
\node[vertex] at (9.1,0.72) {};
\node[vertex] at (9.94,0.72) {};
\node[vertex] at (2.31,-0.72) {};
\node[vertex] at (3.65,-0.72) {};
\node[vertex] at (6.48,-0.72) {};
\node[vertex] at (7.82,-0.72) {};
\node[vertex] at (10.72,-0.72) {};
\node[vertex] at (12.06,-0.72) {};
\node[vertex] at (4.42,-0.72) {};
\node[vertex] at (5.14,-0.72) {};
\node[vertex] at (9.1,-0.72) {};
\node[vertex] at (9.94,-0.72) {};
\node[state,fill=white] at (13.47,0) {0};
\node[inner sep=0pt] at (2.31,1.04) {$x_{1}^1$};
\node[inner sep=0pt] at (3.65,1.04) {$x_{1}^{c(x_{1})}$};
\node[inner sep=0pt] at (6.48,1.04) {$x_{i}^1$};
\node[inner sep=0pt] at (7.82,1.04) {$x_{i}^{c(x_{i})}$};
\node[inner sep=0pt] at (10.72,1.04) {$x_{n}^1$};
\node[inner sep=0pt] at (12.06,1.04) {$x_{n}^{c(x_{n})}$};
\node[inner sep=0pt] at (4.42,1.04) {$a_{1}$};
\node[inner sep=0pt] at (5.14,1.04) {$b_{1}$};
\node[inner sep=0pt] at (9.1,1.04) {$a_{n-1}$};
\node[inner sep=0pt] at (9.94,1.04) {$b_{n-1}$};
\node[inner sep=0pt] at (2.41,-0.46) {$\bar{x}_{1}^1$};
\node[inner sep=0pt] at (3.65,-0.46) {$\bar{x}_{1}^{c(\bar{x}_{1})}$};
\node[inner sep=0pt] at (6.48,-0.46) {$\bar{x}_{i}^1$};
\node[inner sep=0pt] at (7.82,-0.46) {$\bar{x}_{i}^{c(\bar{x}_{i})}$};
\node[inner sep=0pt] at (10.72,-0.46) {$\bar{x}_{n}^1$};
\node[inner sep=0pt] at (11.86,-0.46) {$\bar{x}_{n}^{c(\bar{x}_{n})}$};
\node[inner sep=0pt] at (4.42,-1.04) {$\bar{a}_{1}$};
\node[inner sep=0pt] at (5.14,-1.04) {$\bar{b}_{1}$};
\node[inner sep=0pt] at (9.1,-1.04) {$\bar{a}_{n-1}$};
\node[inner sep=0pt] at (9.94,-1.04) {$\bar{b}_{n-1}$};
\node[inner sep=0pt] at (1.21,0.28) {$\alpha$};
\node[inner sep=0pt] at (1.647,0.28) {$\beta$};
\node[inner sep=0pt] at (12.785,0.3) {$q'_0$};
\node[inner sep=0pt] at (13.47,0.31) {$q_0$};
\end{tikzpicture}}
		\caption{The construction of $N$ from $\phi$. 
			Two clause gadgets are shown:
			$C_j=(x_1\vee\bar{x}_i\vee\bar{x}_n)$ and
			$C_{j'}=(\bar{x}_1\vee x_i\vee x_n)$.
			The edges to $\Gamma_j$ use the first occurrences of its literals,
			and those to $\Gamma_{j'}$ use the last occurrences of its literals.
			All leaves are labelled.}
		\label{fig:main-reduction}
	\end{figure}
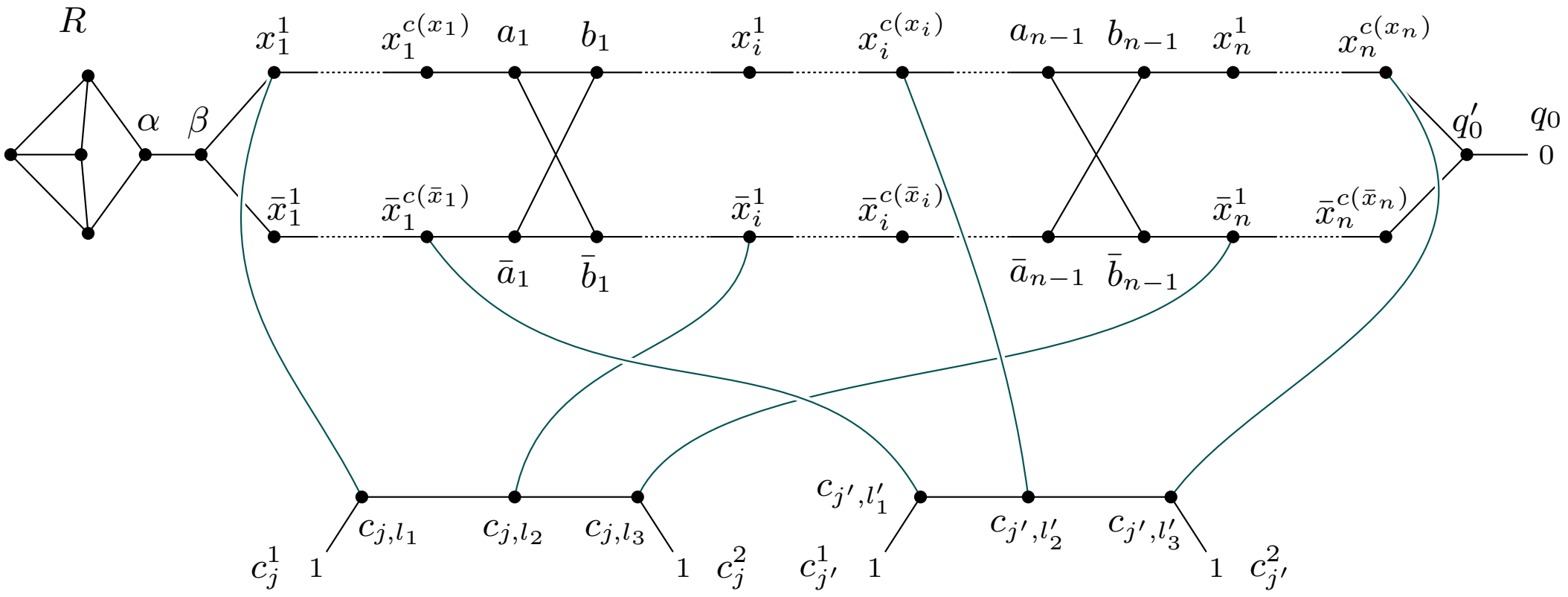

	We now construct an undirected binary phylogenetic network $N$ from $\phi$ (see Figure~\ref{fig:main-reduction}). 
	For each variable $x_i$, add the paths
	$\Pi(x_i)=x_i^1-\cdots-x_i^{c(x_i)}$ and
	$\Pi(\bar{x}_i)=\bar{x}_i^1-\cdots-\bar{x}_i^{c(\bar{x}_i)}$.
	Then for each $i\in[n-1]$, add new vertices
	$a_i,\bar{a}_i,b_i,\bar{b}_i$ and make
	$\{a_i,\bar{a}_i\}$ and $\{b_i,\bar{b}_i\}$ a~$K_{2,2}$-biclique.
	Add the edges $\{x_i^{c(x_i)},a_i\}$ and
	$\{\bar{x}_i^{c(\bar{x}_i)},\bar{a}_i\}$, and the edges
	$\{b_i,x_{i+1}^1\}$ and $\{\bar{b}_i,\bar{x}_{i+1}^1\}$.
	Let $Z$ be the set of vertices introduced so far.
	
	Add a vertex $q'_0$ adjacent to $x_n^{c(x_n)}$ and $\bar{x}_n^{c(\bar{x}_n)}$.
	Add a leaf-neighbor $q_0$ to $q'_0$.  
	Next, add a vertex $\beta$ adjacent to $x_1^1$ and $\bar{x}_1^1$.
	
	Take a copy of $K_4$ on vertices $u_1,u_2,u_3,u_4$,
	subdivide $\{u_1,u_2\}$ with $\alpha$, and add the edge $\{\alpha,\beta\}$.
	We call this component consisting of~$\{u_1,u_2,u_3,u_4,\alpha\}$ the \emph{root-forcing component}~$R$.
	
	For each clause $C_j=(L_1\vee L_2\vee L_3)$, we create a \emph{clause gadget} for $C_j$ as follows.  Add the path
	$\Gamma_j=c_j^1-c_{j,L_1}-c_{j,L_2}-c_{j,L_3}-c_j^2$.
	For each literal $L$ and each occurrence number~$k \in [c(L)]$, add the edge $\{L^k,c_{j,L}\}$.
	We call $L^k$ the \emph{attachment vertex} of $C_j$ for $L$.
	
	The resulting undirected network $N$ has leaf set
	$X=\{q_0\}\cup\{c_j^1,c_j^2:j\in[m]\}$.
	We only give $q_0$ state~0 and we assign state~1 to all other leaves.
	Every non-leaf vertex has degree~3, and $N$ has size polynomial in~$n+m$.
	
	It remains to show that $\phi$ is satisfiable if and only if there is an orientation $D$ of $N$ that admits an extension with one softwired gain and no softwired losses.

	\proofpara{Correctness}
	($\Rightarrow$)
	Suppose that~$\phi$ is satisfied by some assignment $A$ of $x_1, \ldots, x_n$.
    We construct a labelled orientation of $N$ from this assignment.
	
	First subdivide any edge in $R$ and orient~$R$ in a feasible manner.
	This forces $\{\alpha,\beta\}$ to be oriented as $\alpha\beta$.
	
	Next let $P_0$ be the path of $N$ from $\beta$ to $q_0$ that traverses,
	for each variable $x_i$, the path containing vertices corresponding to the literals of $x_i$ that are $\mathsf{false}$ under assignment $A$.
	That is, if $A$ assigns $x_i = \mathsf{true}$, then $P_0$ contains $\bar a_i, \bar x_i^1, \ldots, \bar x_i^{c(\bar x_i)}, \bar b_i$, and if $A$ assigns $x_i = \mathsf{false}$, then $P_0$ contains $a_i, x_i^1, \ldots, x_i^{c(x_i)}, b_i$.
	So, $P_0$ induces a path in~$N$.
	Then define $P_1$ as the path formed by the vertices of $B\setminus V(P_0)$.  Observe that $P_1$ 
	traverses the literals made $\mathsf{true}$ by $A$.
	Let $v^\star \in \{x_1^1, \bar x_1^1\}$ be the first vertex of $P_1$.
	
	Define an extension $\tau$ of $\chi$.
	Every vertex of $P_1$ and every vertex of every clause gadget receives state~$1$.
	All remaining vertices receive state~0, that is, the root, the vertices of~$R$, vertices of $P_0$, $q'_0$, and $q_0$.
	
	Orient $P_0$ away from~$\beta$ and~$P_1$ away from~$v^\star$.
	Orient every remaining edge between $P_0$ and $P_1$ from $P_0$ to $P_1$.
	For each clause $C_j$, choose a literal $L$ made $\mathsf{true}$ by $A$.
	Orient the path $\Gamma_j$ away from $c_{j,L}$ toward its two leaves (see Figure~\ref{fig:clause-gadget}).
	Orient every remaining edge from $Z$ to a clause gadget toward its clause gadget.
	Let~$D$ be the resulting directed graph.
	
	\begin{figure}[t]
		\centering
		\resizebox{\linewidth}{!}{
\begin{tikzpicture}[x=1cm,y=1cm,line cap=round,line join=round,font=\small,
  vertex/.style={circle,fill=black,inner sep=0pt,minimum size=3.2pt},
  state/.style={circle,draw,inner sep=0pt,minimum size=9pt,font=\scriptsize},
  leaf/.style={circle,fill=white,draw=white,inner sep=0pt,minimum size=9pt,font=\scriptsize},
  wire/.style={draw=teal!65!black,preaction={draw=white,line width=2pt}}]
\node[inner sep=0pt] at (2.5,3.28) {Selected $L_1$};
\draw[-Stealth] (1.307,1.19815) -- (0.70749,0.614623);
\draw[-Stealth] (1.41,1.24) -- (2.428,1.24);
\draw[-Stealth] (2.56,1.24) -- (3.578,1.24);
\draw[-Stealth] (3.693,1.19815) -- (4.29251,0.614623);
\draw[-Stealth] (1.35,2.07) -- (1.35,1.35);
\node[state,fill=black,text=white] at (1.35,2.22) {1};
\node[vertex] at (1.35,1.24) {};
\node[inner sep=0pt] at (1.35,2.72) {$L_1^{k_1}$};
\node[inner sep=0pt] at (1.57,0.93) {$c_{j,L_1}$};
\draw[teal!65!black] (1.35,1.24) circle[radius=3.3pt];
\draw[-Stealth] (2.5,2.07) -- (2.5,1.31);
\node[state,fill=white] at (2.5,2.22) {0};
\node[vertex] at (2.5,1.24) {};
\node[inner sep=0pt] at (2.5,2.72) {$L_2^{k_2}$};
\node[inner sep=0pt] at (2.5,0.93) {$c_{j,L_2}$};
\draw[-Stealth] (3.65,2.07) -- (3.65,1.31);
\node[state,fill=white] at (3.65,2.22) {0};
\node[vertex] at (3.65,1.24) {};
\node[inner sep=0pt] at (3.65,2.72) {$L_3^{k_3}$};
\node[inner sep=0pt] at (3.43,0.93) {$c_{j,L_3}$};
\node[leaf,label=above:$c_{j}^{1}$] at (0.6,0.51) {1};
\node[leaf,label=above:$c_{j}^{2}$] at (4.4,0.51) {1};
\node[inner sep=0pt] at (7.85,3.28) {Selected $L_2$};
\draw[-Stealth] (6.657,1.19815) -- (6.05749,0.614623);
\draw[-Stealth] (7.79,1.24) -- (6.772,1.24);
\draw[-Stealth] (7.91,1.24) -- (8.928,1.24);
\draw[-Stealth] (9.043,1.19815) -- (9.64251,0.614623);
\draw[-Stealth] (6.7,2.07) -- (6.7,1.31);
\node[state,fill=white] at (6.7,2.22) {0};
\node[vertex] at (6.7,1.24) {};
\node[inner sep=0pt] at (6.7,2.72) {$L_1^{k_1}$};
\node[inner sep=0pt] at (6.92,0.93) {$c_{j,L_1}$};
\draw[-Stealth] (7.85,2.07) -- (7.85,1.35);
\node[state,fill=black,text=white] at (7.85,2.22) {1};
\node[vertex] at (7.85,1.24) {};
\node[inner sep=0pt] at (7.85,2.72) {$L_2^{k_2}$};
\node[inner sep=0pt] at (7.85,0.93) {$c_{j,L_2}$};
\draw[teal!65!black] (7.85,1.24) circle[radius=3.3pt];
\draw[-Stealth] (9,2.07) -- (9,1.31);
\node[state,fill=white] at (9,2.22) {0};
\node[vertex] at (9,1.24) {};
\node[inner sep=0pt] at (9,2.72) {$L_3^{k_3}$};
\node[inner sep=0pt] at (8.78,0.93) {$c_{j,L_3}$};
\node[leaf,label=above:$c_{j}^{1}$] at (5.95,0.51) {1};
\node[leaf,label=above:$c_{j}^{2}$] at (9.75,0.51) {1};
\node[inner sep=0pt] at (13.2,3.28) {Selected $L_3$};
\draw[-Stealth] (12.007,1.19815) -- (11.4075,0.614623);
\draw[-Stealth] (13.14,1.24) -- (12.122,1.24);
\draw[-Stealth] (14.29,1.24) -- (13.272,1.24);
\draw[-Stealth] (14.393,1.19815) -- (14.9925,0.614623);
\draw[-Stealth] (12.05,2.07) -- (12.05,1.31);
\node[state,fill=white] at (12.05,2.22) {0};
\node[vertex] at (12.05,1.24) {};
\node[inner sep=0pt] at (12.05,2.72) {$L_1^{k_1}$};
\node[inner sep=0pt] at (12.27,0.93) {$c_{j,L_1}$};
\draw[-Stealth] (13.2,2.07) -- (13.2,1.31);
\node[state,fill=white] at (13.2,2.22) {0};
\node[vertex] at (13.2,1.24) {};
\node[inner sep=0pt] at (13.2,2.72) {$L_2^{k_2}$};
\node[inner sep=0pt] at (13.2,0.93) {$c_{j,L_2}$};
\draw[-Stealth] (14.35,2.07) -- (14.35,1.35);
\node[state,fill=black,text=white] at (14.35,2.22) {1};
\node[vertex] at (14.35,1.24) {};
\node[inner sep=0pt] at (14.35,2.72) {$L_3^{k_3}$};
\node[inner sep=0pt] at (14.13,0.93) {$c_{j,L_3}$};
\draw[teal!65!black] (14.35,1.24) circle[radius=3.3pt];
\node[leaf,label=above:$c_{j}^{1}$] at (11.3,0.51) {1};
\node[leaf,label=above:$c_{j}^{2}$] at (15.1,0.51) {1};
\end{tikzpicture}}
		\caption{Orientations of $\Gamma_j$ for $C_j=(L_1\vee L_2\vee L_3)$ for each possible choice of literal vertex in~$P_1$ that satisfies it.
			The clause path is directed away from this vertex toward both leaves.}
		\label{fig:clause-gadget}
	\end{figure}
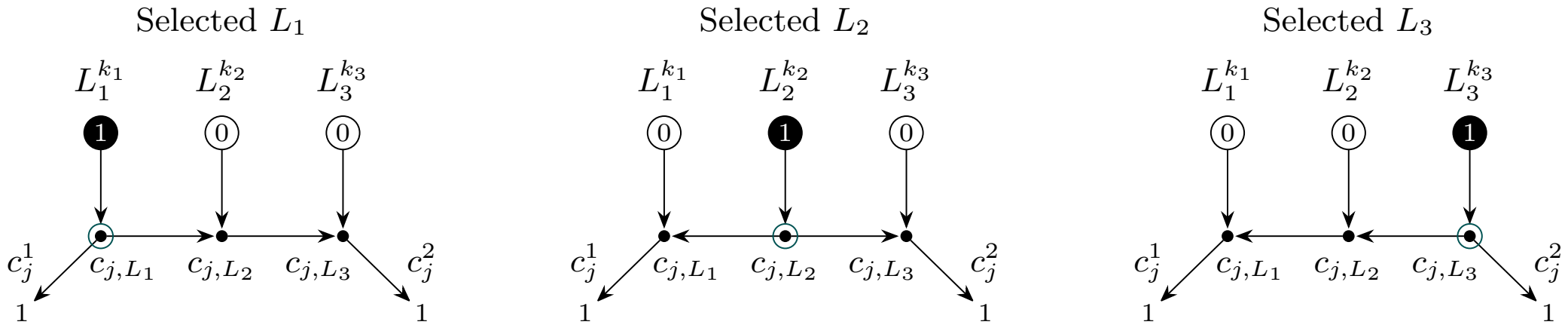

	Every state-$1$ vertex other than $v^\star$ has a state-$1$ parent:
	vertices of $P_1\setminus\{v^\star\}$ have their predecessor on $P_1$;
	for each clause $C_j$, the selected vertex $c_{j,L}$ has an incoming arc from $P_1$; and
	every other vertex of the path $\Gamma_j$ has a parent along the clause path.	
	Both parents of~$v^\star$ have state $0$ and thus it is the only softwired gain.
	Every edge between different states always points towards the state~1 vertex.
	There is thus no loss.

	It remains to verify that~$D$ is a phylogenetic network.
	Every non-root vertex has positive indegree:
	this is obvious for vertices of $P_0$ and $P_1$, each clause gadget receives one arc from~$P_1$ in both orientations, and the other vertices of the gadget have a parent in the gadget.
	Every non-leaf vertex has positive outdegree:
	non-leaf vertices of $P_0$ have their successor on~$P_0$;
	vertices of $P_1$ other than its last vertex have their successor on $P_1$; and
	the last vertex of~$P_1$ has an outgoing edge into a clause gadget.
	Each internal clause vertex has an outgoing edge along the clause path toward a leaf.
	Since $N$ is binary, it follows that only the root is a source and only leaves are sinks.
	Finally, the orientation $D$ is acyclic:
	outside the root block, arcs proceed along $P_0$,
	from $P_0$ to $P_1$, along $P_1$, and into clause gadgets,
	from which no arc exits.
	This concludes this direction of the proof.
	
	\medskip
	\noindent
	($\Leftarrow$)
	Suppose that $(N,\chi)$ admits a labelled orientation
	$(D,\tau)$ with a single softwired gain and no softwired losses.
	
	Let $S=\tau^{-1}(1)$.
	Because the root has state~0, a vertex~$v \in S$ is a root of $D[S]$ if and only if $v$ is a softwired gain.
	Thus $D[S]$ has a unique source $v$.
	Since $D$ is acyclic, every vertex of $S$ is reachable
	from $v$ by a path in $S$, obtained by following parents from that vertex until we reach $v$.
	
	Because there is no softwired loss, every state~0 vertex has a parent with state~0.
	Consequently, there is a directed path $Q$ from $\rho$ to the leaf $q_0$ containing only state-$0$ vertices.
	By definition we have that $V(Q)\cap S=\emptyset$.
	We establish three properties of $Q$.
	
	\begin{claim}\label{claim:zero-path-no-gadget}
		The path $Q$ contains no vertex of a clause gadget.
	\end{claim}
	
	\begin{claimproof}
		Consider a clause $C_j=(L_1\vee L_2\vee L_3)$.
		Both leaves $c_j^1$ and~$c_j^2$ of the path $\Gamma_j$ of the clause gadget belong to $S$.
		The unique source $v$ of $D[S]$ reaches both leaves
		within $D[S]$, and hence cannot itself be a leaf.
		Therefore, their respective parents $c_{j,L_1}$ and
		$c_{j,L_3}$ also belong to $S$.
		Consequently, none of the vertices of~$c_j^1$, $c_{j,L_1}$, $c_{j,L_3}$, or~$c_j^2$ lies on $Q$.
		
		The middle vertex $c_{j,L_2}$ cannot lie on $Q$ either, because
		its only remaining neighbour is in $B$,
		whereas an internal vertex of $Q$ needs two distinct
		neighbours on $Q$.
	\end{claimproof}
	
	\begin{claim}\label{claim:zero-path-whole-literal}
		For every literal $L$, either all or none of the vertices of $\Pi(L)$ lie on $Q$.
	\end{claim}
	
	\begin{claimproof}
		Each literal vertex has exactly one neighbour outside
		$B$, in a clause gadget.
		By Claim~\ref{claim:zero-path-no-gadget}, $Q$ avoids
		all clause gadgets.
		Thus, if a literal vertex belongs to $Q$, both of its
		neighbours in $B$ must be its neighbours along $Q$.
	\end{claimproof}
	
	\begin{claim}\label{claim:zero-path-one-of-two}
		For each variable $x_i$, at least one of $\Pi(x_i)$
		and $\Pi(\bar{x}_i)$ lies entirely on $Q$.
	\end{claim}
	
	\begin{claimproof}
		The root edge lies inside $R$, because otherwise $R$ would need a sink while not having a leaf.
		So, $Q$ must be from $R$ through $\beta$ to $q_0$.
		After deleting all clause gadgets, the vertices of
		$\Pi(x_i)\cup\Pi(\bar{x}_i)$ separate $\beta$ from $q_0$.
		By Claim~\ref{claim:zero-path-no-gadget}, $Q$ avoids
		the clause gadgets, and therefore meets at least one
		of these two literal paths.
		Claim~\ref{claim:zero-path-whole-literal} implies that
		it contains that path entirely.
	\end{claimproof}
	
	We define an assignment $A$ by setting $x_i$ to
	$\mathsf{false}$ if $V(\Pi(x_i))\subseteq V(Q)$,
	and to $\mathsf{true}$ otherwise, if $V(\Pi(x_i))\subseteq V(Q)$.
	We show that $A$ satisfies every clause $C_j$.
	
	Consider a clause $C_j$.
	We argue that there is some literal $L$ occurring in $C_j$ and an occurrence vertex $L^k$ such that $L^k\in S$.
	Recall that every edge between $\Gamma_j$ and $Z$ has the form $\{L^k,c_{j,L}\}$,
	where the $k$-th occurrence of $L$ is in the clause $C_j$.
	
	If $v\notin V(\Gamma_j)$, take a directed path in $D[S]$ from $v$
	to $c_j^1$. The first arc by which this path enters $\Gamma_j$
	has tail $L^k$ for some literal occurrence of $C_j$.
	If $v\in V(\Gamma_j)$, choose $j'\neq j$ and take a directed path
	in $D[S]$ from $v$ to $c_{j'}^1$. The first edge by which this
	path leaves $\Gamma_j$ has head~$L^k$ for some literal occurrence
	of $C_j$. In either case, $L^k$ lies on the chosen path, so
	$L^k\in S$ and hence $L^k\notin V(Q)$.
	
	Let $L^k$ be such a vertex.
	If $L=x_i$, then $\Pi(x_i)$ is not contained in $Q$,
	so $A(x_i)=\mathsf{true}$.
	If $l=\bar{x}_i$, then $\Pi(\bar{x}_i)$ is not
	contained in $Q$, so
	Claim~\ref{claim:zero-path-one-of-two} forces
	$\Pi(x_i)$ to be contained in $Q$, giving
	$A(x_i)=\mathsf{false}$.
	In either case, $l$ is $\mathsf{true}$ under $A$.
	Thus $A$ satisfies every clause of $\phi$.
\end{proof}
\fi

\Cref{thm:parsimony-hardness} and \Cref{lem:zero-loss-parsimony-equivalence} imply the following.

\begin{corollary}\label{cor:swhw/hwsw-hardness}
	\textsc{One-Gain $W_1$-$W_2$-Parsimony Orientation} is NP-hard for each combination~$(W_1,W_2)\in
	\{(\mathsf{soft},\mathsf{soft}),
	(\mathsf{soft},\mathsf{hard}),
	(\mathsf{hard},\mathsf{soft})\}$,
	even when exactly one leaf has state~$0$ and no losses are permitted. 
\end{corollary}

\ifShort
\else
We note that \Cref{cor:swhw/hwsw-hardness} appears as Corollary 3.2 in the short version.
\fi

\ifShort 
We briefly mention one more corollary of \Cref{thm:parsimony-hardness}.  
In a directed network $D$, a \emph{hardwired
cluster} is a set equal to the set of all leaves reachable from a vertex, and a \emph{softwired
cluster} is the set of leaves reachable from a vertex in a tree displayed by $D$ (we refer to~\cite{kelk2014constructing} for definitions).
In the \textsc{Orienting for Hardwired Cluster} problem, we are given an undirected network~$N$ and a subset $C$ of its leaves, and we need to orient~$N$ so that $C$ is a hardwired cluster of the resulting network.
The \textsc{Orienting for Softwired Cluster} problem asks for $C$ to be a softwired cluster instead.
In the appendix, these problems can be shown to be equivalent to orienting with one softwired gain and no hardwired loss, and no softwired loss, respectively.
\else

\subsection{Implications on orientation for cluster problems}
\label{sec:solwiredCluster}

We now relate the two variants with $W_1=\mathrm{soft}$ to cluster
orientation problems, which may be of independent interest.  

\medskip 

\noindent 
\textbf{Hardwired clusters.}
Let $D$ be a rooted network on $X$.  For a vertex $v \in V(D)$, the \emph{cluster} $C_D(v)$ of $v$ is the set of leaves reachable from $v$, i.e., 
$C_D(v) = \{x \in L(D) : x \preceq_D v\}$. We say that $C \subseteq L(D)$ is a \emph{hardwired cluster} of $D$ if there exists $v \in V(D)$ such that $C_D(v) = C$.

\medskip 

\noindent 
\textbf{Displayed trees, switchings, and softwired clusters.}
\ml{[if space is needed, the def of softwired clusters can be streamlined and details moved in the proof]}Let $D$ be a network and let $T$ be a tree satisfying $L(T) = L(D)$.  We say that $D$ \emph{displays} $T$ if $D$ contains a subgraph that is isomorphic to a subdivision of $T$ (a subdivision of $T$ is a tree obtainable by replacing arcs with directed paths).  It is important to note that $T$ does not necessarily contain all vertices of $D$, although we emphasize that the leaves of $T$ must be $L(D)$.   

We then say that $C \subseteq L(D)$ is a \emph{softwired cluster} of $D$ if there exists a tree $T$ displayed by $D$ such that $C$ is a hardwired cluster of $T$.

Alternatively, displayed trees can be obtained from \emph{switchings}.  
A \emph{switching} $T'$ of $D$ retains exactly one incoming arc at each reticulation and all other non-reticulation arcs. It is a rooted tree spanning $V(D)$. Pruning vertices that reach no element in $X$ and suppressing vertices of indegree and outdegree one yields a displayed tree $T$ on $X$. Conversely, every displayed tree is obtained in this way (see, e.g.,~\cite[Observation 2.2]{docker2019displaying}). For a switching $T'$, $C_{T'}(v)$ denotes the set of taxa in $X$ reachable from $v$ in $T'$.

\medskip 

\noindent 
\textbf{Cluster orientation problems.}
In the \textsc{Orienting for Hardwired Cluster} problem, the input is an undirected phylogenetic network $N$ and a set $C \subseteq L(N)$, and the question is whether $N$ admits a network orientation that contains $C$ as a hardwired cluster.  In \textsc{Orienting for Softwired Cluster}, the problem is the same, except that $D$ must contain $C$ as a softwired cluster.

We show that these cluster orientation problems are closely related to two variants of the parsimony orientation problem.  Note that in the directed setting, a similar relationship between softwired clusters and parsimony is established in~\cite{fischer2015computing}.

\ifShort
\begin{lemma}[\appendixstar]
\else
\begin{lemma}
\fi
	\label{lem:cluster-orientation}
	Let $N$ be an undirected binary phylogenetic network on $X$,
	let $\emptyset\ne C\subseteq X$, and define the binary character
	$\chi$ by $\chi(x)=1$ if and only if $x\in C$.
	For each orientation $D$ of $N$, the following statements hold.
	\ifShort
	\begin{inparaenum}
	\else
	\begin{enumerate}
	\fi
		\item $C$ is a softwired cluster of $D$ if and only if $\chi$ has an
		extension $\tau$ to $D$ with $g_D^{\mathrm{soft}}(\tau)=1$ and
		$\ell_D^{\mathrm{soft}}(\tau)=0$.
		\item $C$ is a hardwired cluster of $D$ if and only if $\chi$ has an
		extension $\tau$ to $D$ with $g_D^{\mathrm{soft}}(\tau)=1$ and
		$\ell_D^{\mathrm{hard}}(\tau)=0$.
	\ifShort
	\end{inparaenum}
	\else
	\end{enumerate}
	\fi
\end{lemma}

\ifShort
\else
\begin{proof}
    \todos{the proof only began}\ml{check if better} 
    Let us fix an orientation $D$ of $N$ with planted root $\rho$.
	When we take a switching and prune its vertices that reach no element of $X$, we do not alter the set of hardwired clusters of the switching.  Moreover, suppressing vertices of indegree 1 and outdegree 1 when moving from a subdivided tree to a displayed tree also does not affect the set of clusters.  
	Thus $C$ is a softwired cluster precisely when $C=C_T(v)$ for some
	switching $T$ of $D$ and some vertex $v$.
	
	For the forward direction of either statement, let $H=T$ for a
	switching witnessing the softwired cluster, or let $H=D$ for a
	hardwired cluster. Choose $v$ with $C_H(v)=C$. We may take $v\ne\rho$:
	if $C=X$, the unique child of $\rho$ also witnesses $C$.
	Give state $1$ to $v$ and all its descendants in $H$, and state $0$
	to every other vertex. Since $H$ spans $V(D)$, this defines an
	extension $\tau$ of $\chi$ to $D$. Every state-$1$ vertex other than
	$v$ has a state-$1$ parent on a path from $v$ in $H$. Every parent
	of $v$ in $D$ has state $0$, since a state-$1$ parent would complete
	a directed cycle in $D$. Hence $v$ is the unique softwired gain.
	If $H=T$, every non-root state-$0$ vertex has a state-$0$ parent in
	$T$, so there is no softwired loss. If $H=D$, every child of a
	state-$1$ vertex has state $1$, so there is no hardwired loss.
	
	Conversely, let $\tau$ be an extension with a unique softwired gain $v$.
	Suppose first that there is no softwired loss. At every reticulation
	other than $v$, retain an arc from a parent of the same state.
	Such a parent exists by the gain and loss assumptions. If $v$ is a
	reticulation, retain any incoming arc at $v$. In the resulting
	switching $T$, the arc entering $v$ is the only arc on which the
	state changes. Since $\tau(\rho)=0$, the state-$1$ vertices are exactly
	$v$ and its descendants in $T$. Thus $C_T(v)=C$.
	
	Finally, suppose that there is no hardwired loss. Every descendant
	of $v$ in $D$ has state~$1$. Conversely, starting at any state-$1$
	vertex and following state-$1$ parents backward must terminate, since
	$D$ is finite and acyclic. The terminal vertex is $v$, the unique
	state-$1$ vertex with no state-$1$ parent. Thus $v$ reaches precisely
	the state-$1$ vertices in $D$, and $C_D(v)=C$.
\end{proof}
\fi

Taking $C=\chi^{-1}(1)$ in~\Cref{thm:parsimony-hardness}
and applying~\Cref{lem:cluster-orientation}, we obtain the following.

\fi 

\begin{corollary}
	\label{cor:cluster-orientation}
	\textsc{Orienting for Softwired Cluster} and
	\textsc{Orienting for Hardwired Cluster} are \NP-hard, even when
	$N$ is binary and the desired cluster $C$ has size $|X|-1$.
\end{corollary}

\ifShort
\else
We note that \Cref{cor:cluster-orientation} appears as Corollary 3.3 in the short version.
\fi

\subsection{NP-hardness of orienting into hardwired gains and losses}
\label{sec:hardness-hardwired}

We show that parsimony orientation is NP-hard for one gain (of either type)\nt{of either type? i.e., \{hard or soft\}. More clear.} and~$\ell$ hardwired losses, where~$\ell$ is part of the input.

\ifShort
\begin{theorem}[\appendixstar]
\else
\begin{theorem}
\fi
	\label{thm:steiner-one-gain-hardness}
	For each~$W_1\in\{\mathsf{hard},\mathsf{soft}\}$, $W_2 = \mathsf{hard}$, \textsc{One-Gain $W_1$--$W_2$-Parsimony Orientation} is \NP-hard, even on proper binary networks.
\end{theorem}

\ifShort
\else
We note that \Cref{thm:steiner-one-gain-hardness} appears as Corollary 3.4 in the short version.

\begin{proof}
	\proofpara{Intuition}
	We use the region of 1-leaves to represent a \textsc{Steiner tree}.
	Including a long path with incident $0$-leaves in the $1$-region therefore incurs many hardwired losses.
	In the reduction, we use such paths to model edges in a \textsc{Steiner tree} instance, so the loss budget bounds the number of paths that can be used to connect the terminals.
	We recall the NP-complete \textsc{Steiner tree} problem~\cite[Problem ND12]{GareyJohnson1979}.
	
	\problemdef
	{Unweighted Steiner Tree}
	{A connected simple graph~$H$, a set of terminals~$R\subseteq V(H)$, and a nonnegative integer~$b \in \mathbb{N}_0$.}
	{Does~$H$ contain a tree~$T$ with~$R\subseteq V(T)$ and~$|E(T)|\leq b$?}

	\proofpara{Construction}
	Fix an instance~$(H,R,b)$ of \textsc{Unweighted Steiner Tree}.
	We return yes if~$|R|=1$ and so we may assume that~$|R|\geq2$.
	We may further assume that~$H$ does not have cut-edges by adding a vertex with a new path of length~$b+1$ to every other vertex; all of these new vertices are non-terminals.
	Write~$m:=|E(H)|$ and~$r:=|R|$.
	Set~$A:=4m+r$ and $L:=A+1$.
	
	For every edge~$e=\{u,v\}\in E(H)$, create two vertices~$p_{u,e}$ and~$p_{v,e}$.
	Add a path~$P_e$ between these two vertices with~$L$ new internal vertices, and attach a new 0-leaf to each vertex of~$P_e$, including~$p_{u,e}$ and~$p_{v,e}$.
	Add a vertex~$q_v$ for each~$v \in R$ and assign state~1 to each of these vertices~$q_v$.
	For each vertex~$v\in V(H)$, let $E(v)$ be the set of edges incident to $v$.
	Add some unrooted binary tree~$T_v$ with leaf set~$\{p_{v,e} \mid e\in E(v)\}$ if~$v \not\in R$ and with leaf set~$\{p_{v,e} \mid e\in E(v)\} \cup \{q_v\}$ if~$v \in R$.
	
	Let~$G$ be the resulting graph and let~$\chi$ be the map specified by the leaf states.
	Every non-leaf vertex has degree~3.
	As~$H$ does not have cut-edges, $G$ also does not have non-trivial cut-edges.
	The construction can be performed in polynomial time.
	It remains to show that $H$ admits a Steiner tree with at most~$b$ edges if and only if~$G$ admits an orientation and an extension with a single gain and at most~$k:=Lb+A-1$ losses.
	Consider~\Cref{fig:steiner-parsimony-reduction} for an example.
	
	\begin{figure}[t]
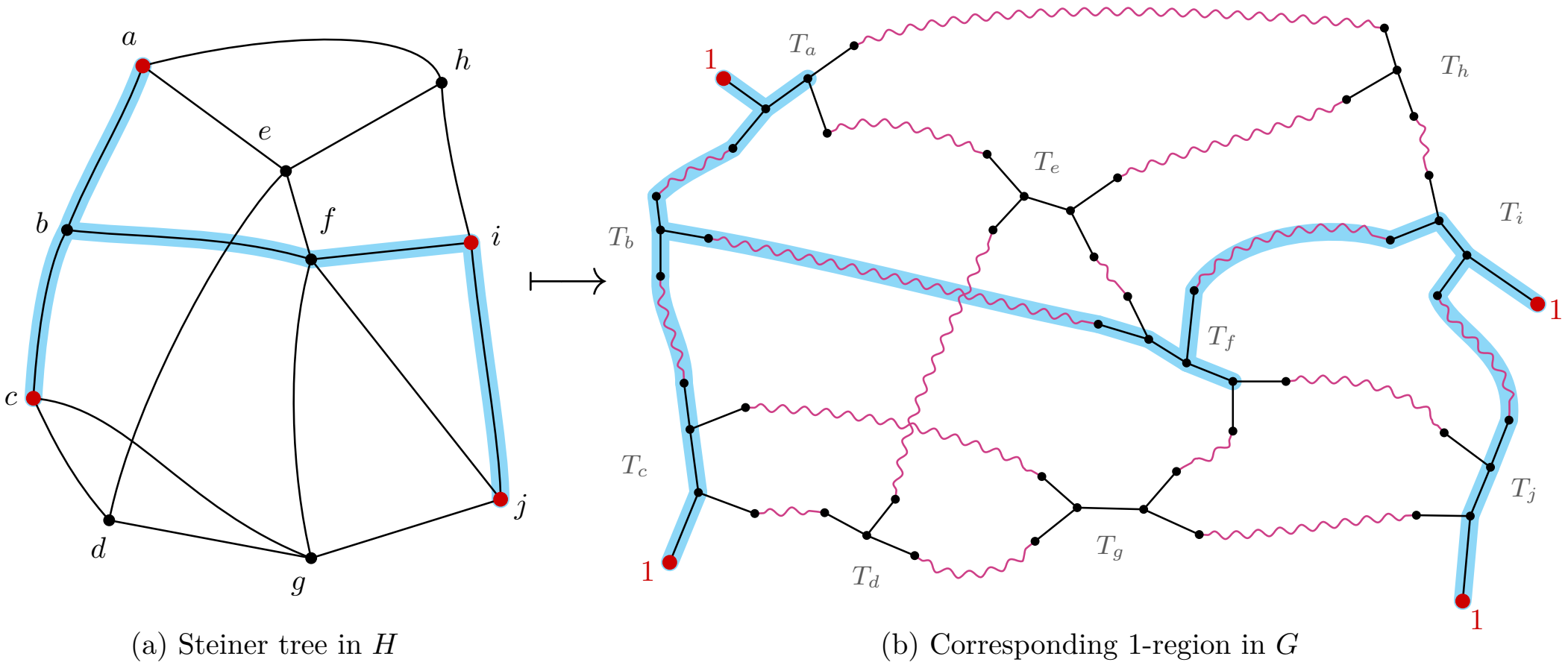

		\centering
		\resizebox{\linewidth}{!}{%
			\tikz[
			x=1cm,y=1cm,font=\normalsize,
			st/edge/.style={draw=black,line width=.65pt,line cap=round,line join=round},
			st/highlight/.style={draw=cyan!40,line width=6pt,line cap=round,line join=round},
			st/path/.style={
				st/edge,draw=magenta!85!black,decorate,
				decoration={
					snake,amplitude=.45mm,segment length=2.6mm,
					pre length=1mm,post length=1mm
				}
			},
			st/vertex/.style={
				circle,draw=black,fill=black,
				inner sep=0pt,minimum size=3.6pt
			},
			st/terminal/.style={
				st/vertex,draw=red!80!black,fill=red!80!black,
				minimum size=4.6pt
			},
			st/port/.style={
				circle,draw=black,fill=black,
				inner sep=0pt,minimum size=2.6pt
			},
			st/gadgetlabel/.style={
				font=\small,text=black!65,fill=white,inner sep=1pt
			}
			]{
				\foreach \v/\x/\y in {
					a/1.35/5.70,
					b/0.45/3.75,
					c/0.05/1.75,
					d/0.95/0.30,
					e/3.05/4.45,
					f/3.35/3.40,
					g/3.35/-0.15,
					h/4.90/5.50,
					i/5.25/3.60,
					j/5.60/0.55}
				\coordinate (H-\v) at (\x,\y);
				
				\draw[st/highlight]
				(H-a) .. controls (1.12,5.05) and (0.72,4.45) .. (H-b);
				\draw[st/highlight]
				(H-b) .. controls (0.18,3.30) and (0.08,2.30) .. (H-c);
				\draw[st/highlight]
				(H-b) .. controls (1.30,3.65) and (2.35,3.70) .. (H-f);
				\draw[st/highlight] (H-f)--(H-i);
				\draw[st/highlight]
				(H-i) .. controls (5.35,2.50) and (5.60,1.20) .. (H-j);
				
				\draw[st/edge]
				(H-a) .. controls (1.12,5.05) and (0.72,4.45) .. (H-b);
				\draw[st/edge] (H-a)--(H-e);
				\draw[st/edge]
				(H-a) .. controls (2.85,6.10) and (4.75,6.20) .. (H-h);
				\draw[st/edge]
				(H-b) .. controls (0.18,3.30) and (0.08,2.30) .. (H-c);
				\draw[st/edge]
				(H-b) .. controls (1.30,3.65) and (2.35,3.70) .. (H-f);
				\draw[st/edge]
				(H-c) .. controls (0.26,1.30) and (0.50,0.80) .. (H-d);
				\draw[st/edge]
				(H-c) .. controls (1.20,1.65) and (1.80,0.45) .. (H-g);
				\draw[st/edge]
				(H-d) .. controls (1.25,1.80) and (2.45,3.90) .. (H-e);
				\draw[st/edge] (H-d)--(H-g);
				\draw[st/edge] (H-e)--(H-f);
				\draw[st/edge] (H-e)--(H-h);
				\draw[st/edge]
				(H-f) .. controls (3.03,2.30) and (3.12,0.80) .. (H-g);
				\draw[st/edge] (H-f)--(H-i);
				\draw[st/edge] (H-f)--(H-j);
				\draw[st/edge] (H-g)--(H-j);
				\draw[st/edge]
				(H-h) .. controls (4.93,4.80) and (5.15,4.00) .. (H-i);
				\draw[st/edge]
				(H-i) .. controls (5.35,2.50) and (5.60,1.20) .. (H-j);
				
				\foreach \v in {b,d,e,f,g,h}
				\node[st/vertex] at (H-\v) {};
				\foreach \v in {a,c,i,j}
				\node[st/terminal] at (H-\v) {};
				
				\node at (1.19,6.03) {$a$};
				\node at (0.15,3.84) {$b$};
				\node at (-0.22,1.75) {$c$};
				\node at (0.82,-0.02) {$d$};
				\node at (2.80,4.90) {$e$};
				\node at (3.55,3.86) {$f$};
				\node at (3.20,-0.48) {$g$};
				\node at (5.15,5.78) {$h$};
				\node at (5.55,3.68) {$i$};
				\node at (5.85,0.46) {$j$};
				
				\node[font=\LARGE] at (6.40,3.10) {$\longmapsto$};
				
				\foreach \v/\x/\y in {
					a0/8.75/5.19,
					a1/9.25/5.55,
					aB/8.36/4.72,
					aE/9.48/4.90,
					aH/9.80/5.94,
					aX/8.25/5.55,
					b0/7.50/3.75,
					bA/7.45/4.15,
					bC/7.50/3.20,
					bF/8.07/3.65,
					c0/7.85/1.38,
					c1/7.95/0.63,
					cB/7.78/1.93,
					cD/8.62/0.38,
					cG/8.51/1.64,
					cX/7.61/-0.20,
					d0/9.95/0.12,
					dC/9.45/0.39,
					dE/10.29/0.55,
					dG/10.52/-0.12,
					e0/11.82/4.15,
					e1/12.37/3.98,
					eA/11.38/4.65,
					eD/11.45/3.75,
					eF/12.65/3.43,
					eH/12.93/4.37,
					f0/13.30/2.45,
					f1/13.75/2.17,
					f2/14.30/1.95,
					fB/12.70/2.63,
					fE/13.05/2.96,
					fG/14.30/1.36,
					fI/13.84/3.03,
					fJ/14.93/1.95,
					g0/12.45/0.45,
					g1/13.24/0.43,
					gC/12.03/0.82,
					gD/11.95/0.05,
					gF/13.63/0.88,
					gJ/13.90/0.13,
					h0/16.25/5.65,
					hA/16.10/6.15,
					hE/15.65/5.30,
					hI/16.45/5.10,
					i0/16.75/3.86,
					i1/17.08/3.45,
					iF/16.17/3.63,
					iH/16.63/4.40,
					iJ/16.73/2.97,
					iX/17.92/2.87,
					j0/17.36/0.93,
					j1/17.12/0.35,
					jF/16.81/1.34,
					jG/16.48/0.36,
					jI/17.58/1.49,
					jX/17.03/-0.66}
				\coordinate (\v) at (\x,\y);
				
				\foreach \u/\v in {
					a0/aX,a0/aB,a0/a1,
					b0/bA,b0/bC,b0/bF,
					c0/cB,c0/c1,c1/cX,
					f0/fB,f1/fI,f0/f1,f1/f2,
					i0/iF,i0/i1,i1/iJ,i1/iX,
					j0/j1,j0/jI,j1/jX}
				\draw[st/highlight] (\u)--(\v);
				
				\draw[st/highlight]
				(aB) .. controls (8.06,4.55) and (7.70,4.40) .. (bA);
				\draw[st/highlight]
				(bC) .. controls (7.46,2.80) and (7.78,2.40) .. (cB);
				\draw[st/highlight]
				(bF) .. controls (9.60,3.38) and (11.50,2.86) .. (fB);
				\draw[st/highlight]
				(fI) .. controls (14.22,3.64) and (15.35,3.88) .. (iF);
				\draw[st/highlight]
				(iJ) .. controls (16.89,2.54) and (17.66,2.30) .. (jI);
				
				\foreach \u/\v in {
					a0/aX,a0/aB,a0/a1,a1/aE,a1/aH,
					b0/bA,b0/bC,b0/bF,
					c0/cB,c0/cG,c0/c1,c1/cD,c1/cX,
					d0/dC,d0/dE,d0/dG,
					e0/eA,e0/eD,e0/e1,e1/eF,e1/eH,
					f0/fB,f1/fI,f0/f1,f0/fE,f1/f2,f2/fG,f2/fJ,
					g0/gC,g0/gD,g0/g1,g1/gF,g1/gJ,
					h0/hA,h0/hE,h0/hI,
					i0/iH,i0/iF,i0/i1,i1/iJ,i1/iX,
					j0/jF,j0/jI,j0/j1,j1/jG,j1/jX}
				\draw[st/edge] (\u)--(\v);
				
				\draw[st/path]
				(aB) .. controls (8.06,4.55) and (7.70,4.40) .. (bA);
				\draw[st/path]
				(aE) .. controls (10.15,5.20) and (10.82,4.78) .. (eA);
				\draw[st/path]
				(aH) .. controls (11.25,6.55) and (14.70,6.28) .. (hA);
				\draw[st/path]
				(bC) .. controls (7.46,2.80) and (7.78,2.40) .. (cB);
				\draw[st/path]
				(bF) .. controls (9.60,3.38) and (11.50,2.86) .. (fB);
				\draw[st/path]
				(cD) .. controls (8.95,0.39) and (9.15,0.44) .. (dC);
				\draw[st/path]
				(cG) .. controls (9.80,1.62) and (11.20,1.31) .. (gC);
				\draw[st/path]
				(dE) .. controls (10.40,1.67) and (11.10,2.76) .. (eD);
				\draw[st/path]
				(dG) .. controls (11.00,-0.48) and (11.55,-0.28) .. (gD);
				\draw[st/path]
				(eF) -- (fE);
				\draw[st/path]
				(eH) .. controls (13.65,4.70) and (14.90,4.89) .. (hE);
				\draw[st/path]
				(fG) .. controls (14.26,1.12) and (13.85,1.04) .. (gF);
				\draw[st/path]
				(fI) .. controls (14.22,3.64) and (15.35,3.88) .. (iF);
				\draw[st/path]
				(fJ) .. controls (15.64,2.03) and (16.35,1.88) .. (jF);
				\draw[st/path]
				(gJ) .. controls (14.65,0.08) and (15.68,0.34) .. (jG);
				\draw[st/path]
				(hI) .. controls (16.62,4.94) and (16.50,4.62) .. (iH);
				\draw[st/path]
				(iJ) .. controls (16.89,2.54) and (17.66,2.30) .. (jI);
				
				\foreach \v in {
					a0,a1,aB,aE,aH,
					b0,bA,bC,bF,
					c0,c1,cB,cD,cG,
					d0,dC,dE,dG,
					e0,e1,eA,eD,eF,eH,
					f0,f1,f2,fB,fE,fG,fI,fJ,
					g0,g1,gC,gD,gF,gJ,
					h0,hA,hE,hI,
					i0,i1,iF,iH,iJ,
					j0,j1,jF,jG,jI}
				\node[st/port] at (\v) {};
				
				\foreach \v in {aX,cX,iX,jX}
				\node[st/terminal] at (\v) {};
				
				\node[st/gadgetlabel] at (9.20,5.95) {$T_a$};
				\node[st/gadgetlabel] at (7.04,3.66) {$T_b$};
				\node[st/gadgetlabel] at (7.20,0.95) {$T_c$};
				\node[st/gadgetlabel] at (9.95,-0.37) {$T_d$};
				\node[st/gadgetlabel] at (12.10,4.55) {$T_e$};
				\node[st/gadgetlabel] at (14.18,2.46) {$T_f$};
				\node[st/gadgetlabel] at (12.85,-0.03) {$T_g$};
				\node[st/gadgetlabel] at (16.95,5.70) {$T_h$};
				\node[st/gadgetlabel] at (17.62,3.95) {$T_i$};
				\node[st/gadgetlabel] at (17.77,0.65) {$T_j$};
				
				\node[text=red!80!black] at (8.10,5.78) {$1$};
				\node[text=red!80!black] at (7.35,-0.31) {$1$};
				\node[text=red!80!black] at (18.14,2.80) {$1$};
				\node[text=red!80!black] at (17.20,-0.88) {$1$};
				
				\node at (2.80,-1.20) {(a) Steiner tree in $H$};
				\node at (12.60,-1.20) {(b) Corresponding 1-region in $G$};
			}%
		}
		\caption{Example of the reduction from \textsc{Unweighted Steiner Tree}.
			Red vertices are terminals in~$H$ and 1-leaves in~$G$.
			Cyan marks an optimal Steiner tree and the corresponding 1-region.
			Magenta snakes represent the paths~$P_e$ with~$L$ internal vertices; all pendant 0-leaves are omitted.}
		\label{fig:steiner-parsimony-reduction}
	\end{figure}
	
	\proofpara{Correctness}
	Suppose that~$H$ has a Steiner tree~$T$ with at most~$b$ edges.
	Let~$S$ contain the internal vertices of~$T_v$ for~$v\in V(T)$, all non-leaf vertices of~$P_e$ for~$e\in E(T)$, and all 1-leaves.
	Let~$\delta_G(S)$ be the set of edges incident with exactly one vertex of~$S$.
	We note that the endpoints of the paths~$p_e$ for~$e=\{u,v\}$ are leaves of~$T_u$ and~$T_v$.
	Then, because~$T$ is connected, $G[S]$ is connected.
	We extend~$\chi$ to~$G$ by assigning state~1 to vertices in~$S$ and state~0 to all other vertices.
	The set~$\delta_G(S)$ consists of the leaf-edges on selected paths and some extremal edges of trees~$T_v$ for~$v\in V(T)$.
	There are at most~$2m+r$ extremal edges in trees~$T_u$.
	Consequently, $|\delta_G(S)| \leq L \cdot |E(T)| + (2m+r) \leq Lb+A < k+1$.
	
	Every component of~$G-S$ contains a 0-leaf:
	an unselected path has all its 0-leaves and an unselected tree~$T_v$ cannot be adjacent with a selected path.
	Hence, the set~$\delta_G(S)$ is an inclusion-minimal separator\todos{@Nadia, check out the definition in \Cref{subsec:hw-single-gain-characterization}. We will probably need to put this further up in the paper.} between the 1-leaves and the 0-leaves.
	By~\Cref{lem:hw-no-rooting-component}, there are an orientation~$D$ of~$G$ and an extension~$\tau$ such that a)~$\tau(v)=1$ if and only if~$v\in S$ and b)~$D$ admits one hardwired gain, and~$|\delta_G(S)|-1\leq k$ hardwired losses.
	The resulting extension also has exactly one softwired gain, and therefore is feasible for either choice of~$W_1$.

	Conversely, suppose that~$G$ has an orientation~$D$ and an extension~$\tau$ with one~\mbox{$W_1$-wired} gain and at most~$k$ hardwired losses.
	Consider the subgraph of~$D$ induced by its state-1 vertices~$S$.
	Each source of this subgraph has only state-0 parents in~$D$, and hence contributes at least one hardwired gain and exactly one softwired gain.
	Since the root of~$D$ has state~$0$, the one-gain assumption implies that this subgraph has a unique source.
	Every vertex of a finite acyclic digraph is reachable from a source, so the state-1 vertices form a connected region.
	In particular, $G[S]$ is connected.
	
	Let~$E_S:=\{e\in E(H) \mid V(P_e)\subseteq S \cup L(G)\}$ where~$L(G)$ is the leaf-set of~$G$.
	Let~$h:=|E_S|$.
	A path in~$G[S]$ between two 1-leaves can pass between vertex trees only by traversing an entire edge path~$P_e$.
	So, the graph~$(V(H),E_S)$ has a connected component containing all terminals.
	Thus~$H$ has a Steiner tree with at most~$h$ edges.
	
	It remains to bound~$h$ using the hardwired losses.
	Each of the~$L \cdot h$ internal vertices on paths corresponding to~$E_S$ has state~$1$ and an adjacent 0-leaf.
	The pendant edge must be directed towards that leaf and hence is a hardwired loss, unless it is the root edge.
	As only one edge is subdivided by the root, at most one of these losses can be avoided in this way.
	Therefore, $L \cdot h \leq k+1 = Lb+A < L \cdot (b+1)$.
	It follows that~$h\leq b$ and we have a Steiner tree of the required size.
\end{proof}
\fi


\section{Hardwired Orientation is FPT in the number of losses}

We saw in \Cref{thm:steiner-one-gain-hardness} that finding a labelled orientation that admit a single hardwired gain and~$\ell$ hardwired losses is \NP-hard.
In this section, we present an \FPT-algorithm for \textsc{One-Gain $\mathsf{hard}$--$\mathsf{hard}$-Parsimony Orientation} with respect to the number of losses~$\ell$.
As a consequence, \textsc{One-Gain $\mathsf{hard}$--$\mathsf{hard}$-Parsimony Orientation} can be solved in polynomial time if the number of losses~$\ell$ is logarithmic in the input size and, in particular, if no losses are permitted---giving a sharp contrast to the other three variants considered in this paper.

Throughout this section, let~$G$ denote the input network.
For a set of vertices~$S\subseteq V(G)$, let~$\delta_{G}(S) := \{ \{u,v\} \in E(G) \mid u\in S\text{ and }v\notin S\}$ be the \emph{boundary} of~$S$.

\medskip

\noindent 
\textbf{Algorithmic idea.}
Assume we already have an extension~$\tau$ of~$\chi$.
With one hardwired gain and at most~$\ell$ hardwired losses, the regions assigned states~$0$ and~$1$ by~$\tau$ have a boundary of size at most~$\ell+1$.
The unique gain edge enters the region~$S$ assigned state~$1$.
Once a directed path has left this region through a loss, it cannot return, since returning would require a second gain or a return through the first gain, and thus a directed cycle.
It follows that~$G[S]$ is connected, though the region assigned state~$0$ need not be connected.

\looseness=-1
This turns the problem into finding a connected set of vertices that contains all 1-leaves but no 0-leaf, and has a boundary of size at most~$\ell+1$.
We find such a set by enumerating \emph{important edge separators} between the 1-leaves and the 0-leaves, additionally separating the attachment vertex of a root-forcing component if one exists.
Important 
separators represent all separators of no smaller size whose reachable side they contain.
The point particular to our setting is that enlarging this set~$S$ preserves its connectivity, since the original connected 1-region already joins all 1-leaves, and every newly reached vertex has a path to one of these leaves.

When the graph allows us to place the root freely, we place it on one boundary edge and use that edge as the gain.
All other boundary edges become losses.
For the remaining edges, we use the linear-time algorithm of Bulteau, Weller, and Zhang to find an orientation for an undirected phylogenetic-network on subcubic graphs~\cite{BulteauWellerZhang2023}.
We show that our cut conditions ensure that the necessary local orientations exist.
We apply their construction separately to the 1-region and to every component outside it, representing prescribed boundary arcs by artificial roots and leaves.
If the graph contains a component~$C$ that enforces the containment of the root, we need to alter the construction slightly.
In this case, we have to find a cut that ensures that~$C$ is on the 0-side and that the unique gain edge has a path from said component that can be extended to an orientation.
For this, we use the connection between min-cut and max-flow.

\subsection{Connections between cuts and orientations}
\label{subsec:hw-single-gain-characterization}

We first show that specific cut conditions contain all information needed for an orientation.
For disjoint vertex sets~$A,B\subseteq V(G)$, an \emph{$A$--$B$ edge separator} is a set~$F\subseteq E(G)$ such that~$G-F$ contains no path from~$A$ to~$B$.
Let~$R_A(F)$ be the set of vertices~$v$ that are reachable from some vertex of~$A$ in~$G-F$.
Thus~$R_A(F)$ and~$B$ are disjoint for every~$A$--$B$ edge separator~$F$.
A separator is \emph{inclusion-minimal} if none of its proper subsets is an $A$--$B$ edge separator.
For such a separator, every removed edge is needed, and hence~$F=\delta_{G}(R_A(F))$.

We are now ready to show the connection between cuts and orientations.


\begin{lemma}
	\label{lem:hw-no-rooting-component}
	Suppose that~$G$ is proper and that~$F$ is an inclusion-minimal $X_1$--$X_0$ edge separator.
	There are an orientation of~$G$ and an extension~$\tau$ of the character with exactly one hardwired gain, exactly~$|F|-1$ hardwired losses, and~($\tau(v)=1$ if and only if~$v\in R_{X_1}(F)$)\ml{slightly awkward to have this condition in parentheses, could we say $\tau^{-1}(1) = R_{X_1}(F)$?}, if and only if~$G[R_{X_1}(F)]$ is connected.
	If they exist, they can be constructed in~$\Oh(n)$ time.
\end{lemma}

%
\begin{proof}
	In a solution to \textsc{One-Gain $\mathsf{hard}$--$\mathsf{hard}$-Parsimony Orientation}, every directed path from the root to a 1-vertex uses that gain and cannot leave the 1-region and return to it.
	Consequently,~$G[R_{X_1}(F)]$ is connected.
	
	Conversely, suppose that~$F$ is an inclusion-minimal $X_1$--$X_0$ edge separator.
	Choose any edge~$e=\{u,v\}\in F$ with~$u\in R_{X_1}(F)$, subdivide~$e$, and place the root~$\rho$ on~$e$, which is possible because $G$ is assumed to be proper.
	Thus~$\rho u$ carries a hardwired gain.
	Direct~$\rho v$ towards the 0-side, and direct every other edge of~$F$ from the 1-side to the 0-side as a loss.
	Because~$F$ is inclusion-minimal, every component of~$G-R_{X_1}(F)$ contains a 0-leaf.
	Apply \Cref{lem:hw-bwz-rooted-orientation} to~$G[R_{X_1}(F)]$ with~$u$ as the root, adding an artificial leaf for each of the other cut-edges.
	Apply it independently to every component $C_0$ on the 0-side, adding a root-vertex~$\rho_{C_0}$ and making it adjacent to every vertex in~$C_0$ that is incident with an edge in~$F$.
	The auxiliary graphs are proper, connected, and every non-root has degree at most~$3$, so \Cref{lem:hw-bwz-rooted-orientation} can be applied.
	By the constructions, in the auxiliary graphs for the~1-component, the cut-edges other than the rooting edge are directed outwards and in all~0-components, they are directed inwards.
	We can thus put the independently computed orientations together to form an orientation of the whole graph.
	The extension of~$\tau$ is given in this construction.
	This shows the backwards direction.
\end{proof}

When the root is forced into a root-forcing component, choosing the gain on an arbitrary edge of~$F$ is no longer possible.
We recover the statement for graphs with at most one root-forcing component.
For this, we need the following auxiliary statement.

\ifShort
\begin{lemma}[\appendixstar]
\else
\begin{lemma}
\fi
	\label{lem:hw-rooted-partial-extension}
    Let~$H$ be a proper graph of maximum degree~3 with a designated degree-one root~$r$.
    Suppose that a connected subgraph~$J$ of~$H$ is already oriented acyclically, contains every leaf of~$H$, has~$r$ as its only root, makes every other original leaf a sink, and has no sink other than leaves.
    This partial orientation extends to an orientation of~$H$ into a phylogenetic network in~$\Oh(n)$ time.
\end{lemma}

\ifShort
\else
\begin{proof}
	First orient any missing edge whose endpoints are both in~$V(J)$ from earlier to later in a topological order of~$J$.
	We may thus assume that~$J$ contains every such edge.
	Every vertex~$w\in V(J)$ adjacent to~$H-V(J)$ has positive indegree and outdegree in~$J$ and total degree at most~$3$; hence it has precisely one edge leaving~$J$ and has indegree and outdegree~1 within~$J$.
	In particular, orienting its remaining incident edge in either direction preserves its required degrees.
	Every component~$U$ of~$H-V(J)$ has at least two edges between~$U$ and~$V(J)$, since a unique edge would be a bridge separating the leafless component~$U$ from all original leaves of~$H$, contradicting that~$H$ is proper.
	Their endpoints in~$J$ are distinct by the preceding degree observation.
	Replace every attachment edge~$\{w,u\}$, with~$w\in V(J)$ and~$u\in U$, by an artificial leaf~$a_w$ adjacent to~$u$, and call the resulting graph~$H_U$.
	The graph~$H_U$ is proper: a leafless component separated by a bridge or articulation vertex would also be a leafless component of~$H$.
	It has at least two artificial leaves and maximum degree~$3$.
	Fix a topological order of~$J$ and choose the earliest attachment vertex~$w$ of~$U$.
	Apply~\Cref{lem:hw-bwz-rooted-orientation} to~$H_U$ with~$a_w$ as its designated source.
	Replace its source arc~$a_wu$ by~$wu$ and each other artificial leaf arc~$ua_z$ by~$uz$.
	Thus~$w$ is the only attachment at which an arc enters~$U$; every arc leaving~$U$ reaches an attachment later than~$w$.
	Since~$w$ already has an outgoing arc in~$J$ and another attachment exists, no new sink is created at~$w$ or inside~$U$.
	A directed cycle involving~$U$ would require a path in~$J$ from a later attachment back to~$w$, contrary to the topological order.
	The same argument applies when several components are attached, and all auxiliary graphs and orientations have total size~$\Oh(n)$.
\end{proof}
\fi

To handle a root-forcing component~$C$ for a given cut, we observe that we need to find a path from~$C$ to the region that is supposed to be assigned~$1$, and then find an orientation that is acyclic and connects all remaining cut edges to leaves in the~0-region.
For this, we use the connection between minimum cuts and maximum flows.

Define a separator~$F \subseteq E(H)$ to be \emph{linked} if~$F=\delta_G(R_{X_1}(F))$ and~$F$ is a minimum edge cut between~$R_{X_1}(F)$ and~$X_0\cup\{b\}$ in~$H$, where $b$ is some vertex in~$C$.
We observe that if~$H$ has maximum degree~$3$, then the minimality of a linked cut~$F$ ensures that every vertex~$v \not\in R_{X_1}(F)$ is incident with at most one edge of~$F$. Indeed, suppose that~$v \not\in R_{X_1}(F)$ is incident with two edges~$e_1$ and~$e_2$ in~$F$. Then~$v$ has only one more incident edge~$e_3$, and~$(F\setminus\{e_1,e_2\}) \cup \{e_3\}$ is a separator of strictly smaller size.
A linked cut~$F$ is not only inclusion-minimal but also a minimum cut.
This allows us to use the connection between minimum cuts and maximum flows to find a path between~$C$ and~$R_{X_1}(F)$ that allows an acyclic orientation of the rest of the graph.

\ifShort
\begin{lemma}[\appendixstar]
\else
\begin{lemma}
\fi
	\label{lem:hw-rooting-component-cut}
	Suppose that~$C$ is the unique root-forcing component and that~$F$ is an inclusion-minimal, linked $X_1$--$(X_0\cup\{b\})$  edge separator, $b$ some vertex in~$C$.
	There are an orientation of~$G$ and an extension~$\tau$ with the root inside~$C$, exactly one hardwired gain, exactly~$|F|-1$ hardwired losses, and~($\tau(v)=1$ if \ml{$\tau^{-1}(v)$} and only if~$v\in R_{X_1}(F)$), if and only if~$G[R_{X_1}(F)]$ is connected.
	Given~$F$, they can be constructed in~$\Oh(|F| \cdot n)$ time.
\end{lemma}

\begin{figure}[t]
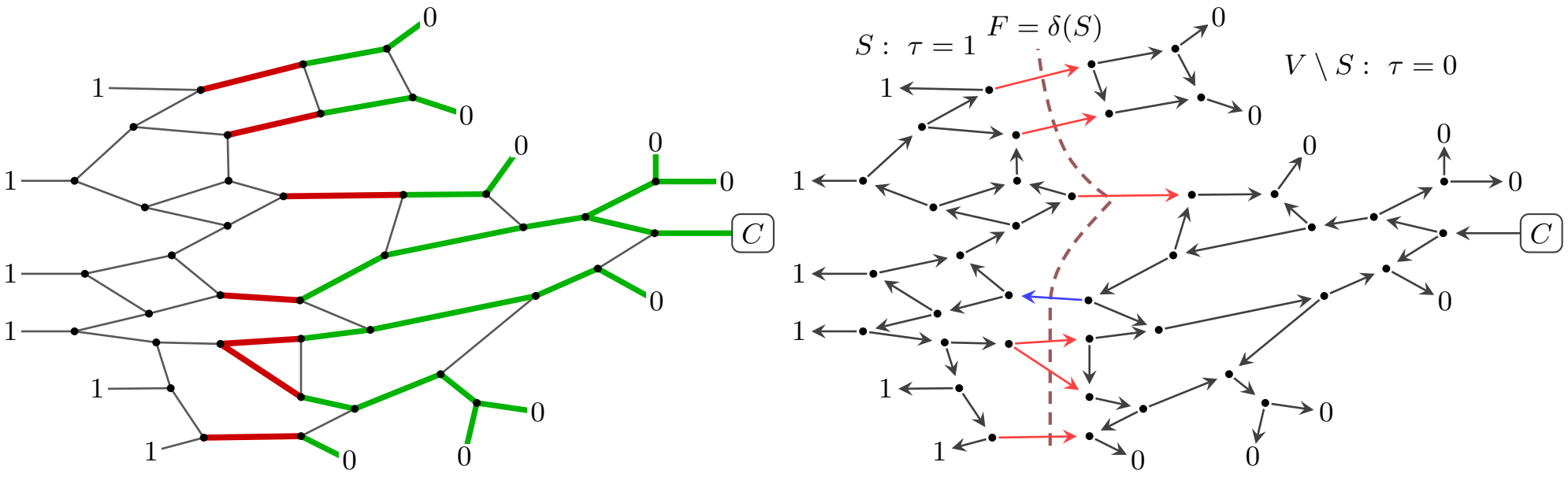

	\centering
	\tikz[
	scale=.62,
	every node/.style={scale=.75},
	x=1.40cm,y=1cm,
	base/.style={draw=black!65,line width=0.5pt},
	witness/.style={draw=green!70!black,line width=1.35pt},
	cut/.style={draw=red!80!black,line width=1.45pt},
	vertex/.style={circle,fill=black,inner sep=0pt,minimum size=2.5pt},
	leaf/.style={fill=white,inner sep=1pt,font=\small},
	component/.style={draw=black!75,fill=white,rounded corners=2pt,inner sep=3pt,font=\small}
	]{
		\coordinate (sa) at (2.56,5.14);
		\coordinate (sb) at (1.91,4.64);
		\coordinate (sc) at (1.34,3.91);
		\coordinate (sd) at (2.82,4.53);
		\coordinate (se) at (2.83,3.91);
		\coordinate (sf) at (2.02,3.55);
		\coordinate (sg) at (2.82,3.30);
		\coordinate (sh) at (3.36,3.70);
		\coordinate (sk) at (2.28,2.90);
		\coordinate (sl) at (1.44,2.65);
		\coordinate (sm) at (2.75,2.36);
		\coordinate (sn) at (2.06,2.11);
		\coordinate (so) at (1.34,1.87);
		\coordinate (sp) at (2.13,1.72);
		\coordinate (sq) at (2.27,1.10);
		\coordinate (sr) at (2.75,1.70);
		\coordinate (st) at (2.59,0.43);
		\coordinate (oneA) at (1.57,5.17);
		\coordinate (oneB) at (0.72,3.91);
		\coordinate (oneC) at (0.72,2.65);
		\coordinate (oneD) at (0.72,1.87);
		\coordinate (oneE) at (1.56,1.09);
		\coordinate (oneF) at (2.08,0.24);
		\coordinate (ra) at (3.55,5.49);
		\coordinate (rb) at (4.36,5.70);
		\coordinate (rc) at (3.72,4.82);
		\coordinate (rd) at (4.61,5.04);
		\coordinate (rp) at (4.52,3.72);
		\coordinate (rq) at (5.32,3.73);
		\coordinate (rr) at (5.68,3.28);
		\coordinate (rm) at (4.34,2.90);
		\coordinate (re) at (3.52,2.29);
		\coordinate (rs) at (6.28,3.42);
		\coordinate (ru) at (6.96,3.90);
		\coordinate (rv) at (6.95,3.20);
		\coordinate (rw) at (6.40,2.72);
		\coordinate (rh) at (3.53,1.77);
		\coordinate (ri) at (3.53,0.98);
		\coordinate (rj) at (4.20,1.89);
		\coordinate (rk) at (5.80,2.35);
		\coordinate (rn) at (4.05,0.82);
		\coordinate (rl) at (4.88,1.29);
		\coordinate (rt) at (5.23,0.90);
		\coordinate (rz) at (3.53,0.45);
		\coordinate (zeroA) at (4.78,6.13);
		\coordinate (zeroB) at (5.13,4.80);
		\coordinate (zeroC) at (5.66,4.39);
		\coordinate (zeroD) at (6.96,4.43);
		\coordinate (zeroE) at (7.65,3.90);
		\coordinate (zeroF) at (6.97,2.28);
		\coordinate (zeroG) at (5.82,0.78);
		\coordinate (zeroH) at (5.11,0.18);
		\coordinate (zeroI) at (4.00,0.12);
		\coordinate (rootC) at (7.90,3.20);
		\foreach \from/\to in {
			sa/sb,sb/sc,sb/sd,sd/se,sc/sf,sf/se,sf/sg,se/sh,sh/sg,
			sg/sk,sk/sl,sk/sm,sl/sn,sm/sn,sn/so,so/sp,sp/sq,sp/sr,sq/st,
			sa/oneA,sc/oneB,sl/oneC,so/oneD,sq/oneE,st/oneF,
			ra/rc,rb/rd,rp/rm,rq/rr,rv/rw,re/rj,rh/ri,rk/rl,rn/rz} \draw[base] (\from)--(\to);
		\foreach \from/\to in {
			ra/rb,rb/zeroA,rc/rd,rd/zeroB,rp/rq,rq/zeroC,
			re/rm,rm/rr,rr/rs,rs/ru,ru/zeroD,ru/zeroE,rs/rv,rv/rootC,
			rh/rj,rj/rk,rk/rw,rw/zeroF,ri/rn,rn/rl,rl/rt,rt/zeroG,rt/zeroH,rz/zeroI} \draw[witness] (\from)--(\to);
		\foreach \from/\to in {sa/ra,sd/rc,sh/rp,sm/re,sr/rh,sr/ri,st/rz} \draw[cut] (\from)--(\to);
		\foreach \point in {sa,sb,sc,sd,se,sf,sg,sh,sk,sl,sm,sn,so,sp,sq,sr,st,ra,rb,rc,rd,rp,rq,rr,rm,re,rs,ru,rv,rw,rh,ri,rj,rk,rn,rl,rt,rz} \node[vertex] at (\point) {};
		\foreach \point in {oneA,oneB,oneC,oneD,oneE,oneF} \node[leaf] at (\point) {$1$};
		\foreach \point in {zeroA,zeroB,zeroC,zeroD,zeroE,zeroF,zeroG,zeroH,zeroI} \node[leaf] at (\point) {$0$};
		\node[component] at (rootC) {$C$};
	}
	\tikz[
		scale=.62,
		every node/.style={scale=.75},
		x=1.40cm,y=1cm,
		base/.style={draw=black!65,line width=0.5pt},
		witness/.style={draw=green!70!black,line width=1.35pt},
		cut/.style={draw=red!80!black,line width=1.45pt},
		vertex/.style={circle,fill=black,inner sep=0pt,minimum size=2.5pt},
		leaf/.style={fill=white,inner sep=1pt,font=\small},
		component/.style={draw=black!75,fill=white,rounded corners=2pt,inner sep=3pt,font=\small}
	]{
		\coordinate (sa) at (2.56,5.14);
		\coordinate (sb) at (1.91,4.64);
		\coordinate (sc) at (1.34,3.91);
		\coordinate (sd) at (2.82,4.53);
		\coordinate (se) at (2.83,3.91);
		\coordinate (sf) at (2.02,3.55);
		\coordinate (sg) at (2.82,3.30);
		\coordinate (sh) at (3.36,3.70);
		\coordinate (sk) at (2.28,2.90);
		\coordinate (sl) at (1.44,2.65);
		\coordinate (sm) at (2.75,2.36);
		\coordinate (sn) at (2.06,2.11);
		\coordinate (so) at (1.34,1.87);
		\coordinate (sp) at (2.13,1.72);
		\coordinate (sq) at (2.27,1.10);
		\coordinate (sr) at (2.75,1.70);
		\coordinate (st) at (2.59,0.43);
		\coordinate (oneA) at (1.57,5.17);
		\coordinate (oneB) at (0.72,3.91);
		\coordinate (oneC) at (0.72,2.65);
		\coordinate (oneD) at (0.72,1.87);
		\coordinate (oneE) at (1.56,1.09);
		\coordinate (oneF) at (2.08,0.24);
		\coordinate (ra) at (3.55,5.49);
		\coordinate (rb) at (4.36,5.70);
		\coordinate (rc) at (3.72,4.82);
		\coordinate (rd) at (4.61,5.04);
		\coordinate (rp) at (4.52,3.72);
		\coordinate (rq) at (5.32,3.73);
		\coordinate (rr) at (5.68,3.28);
		\coordinate (rm) at (4.34,2.90);
		\coordinate (re) at (3.52,2.29);
		\coordinate (rs) at (6.28,3.42);
		\coordinate (ru) at (6.96,3.90);
		\coordinate (rv) at (6.95,3.20);
		\coordinate (rw) at (6.40,2.72);
		\coordinate (rh) at (3.53,1.77);
		\coordinate (ri) at (3.53,0.98);
		\coordinate (rj) at (4.20,1.89);
		\coordinate (rk) at (5.80,2.35);
		\coordinate (rn) at (4.05,0.82);
		\coordinate (rl) at (4.88,1.29);
		\coordinate (rt) at (5.23,0.90);
		\coordinate (rz) at (3.53,0.45);
		\coordinate (zeroA) at (4.78,6.13);
		\coordinate (zeroB) at (5.13,4.80);
		\coordinate (zeroC) at (5.66,4.39);
		\coordinate (zeroD) at (6.96,4.55);
		\coordinate (zeroE) at (7.65,3.90);
		\coordinate (zeroF) at (6.97,2.28);
		\coordinate (zeroG) at (5.82,0.78);
		\coordinate (zeroH) at (5.11,0.18);
		\coordinate (zeroI) at (4.00,0.12);
		\coordinate (rootC) at (7.90,3.20);
		\draw[
		densely dashed,
		draw=red!40!black!65,
		line width=.8pt
		]
		(3.02,5.85)
		.. controls (3.08,5.05) and (3.22,4.42) .. (3.37,4.15)
		.. controls (3.50,3.90) and (3.65,3.74) .. (3.75,3.65)
		.. controls (3.45,3.20) and (3.15,2.80) .. (3.15,2.20)
		-- (3.15,.25);
		
		\node[
		fill=white,
		inner sep=2pt,
		font=\small
		] at (3.10,5.98) {$F=\delta(S)$};
		
		\node[font=\small] at (1.85,5.75)
		{$S:\ \tau=1$};
		\node[font=\small] at (6.25,5.45)
		{$V\setminus S:\ \tau=0$};
		
		\foreach \from/\to in {
			sb/sa,sc/sb,sb/sd,se/sd,
			sf/sc,sf/se,sg/sf,sh/se,sg/sh,
			sk/sg,sl/sk,sm/sk,sn/sl,sm/sn,
			sn/so,so/sp,sp/sq,sp/sr,sq/st,
			sa/oneA,sc/oneB,sl/oneC,
			so/oneD,sq/oneE,st/oneF%
		} {
			\draw[
			-stealth,
			draw=black!75,
			line width=.5pt,
			shorten <=1.5pt,
			shorten >=3pt
			] (\from)--(\to);
		}
		
		\foreach \from/\to in {
			ra/rc,rb/rd,rm/rp,rr/rq,rv/rw,
			re/rj,rh/ri,rk/rl,rn/rz,
			ra/rb,rb/zeroA,rc/rd,rd/zeroB,
			rp/rq,rq/zeroC,rm/re,rr/rm,
			rs/rr,rs/ru,ru/zeroD,ru/zeroE,
			rv/rs,rootC/rv,rh/rj,rj/rk,
			rk/rw,rw/zeroF,ri/rn,rn/rl,
			rl/rt,rt/zeroG,rt/zeroH,rz/zeroI%
		} {
			\draw[
			->,>=stealth,
			draw=black!75,
			line width=.5pt,
			shorten <=1.5pt,
			shorten >=3pt
			] (\from)--(\to);
		}
		
		\foreach \from/\to in {
			sa/ra,sd/rc,sh/rp,
			sr/rh,sr/ri,st/rz%
		} {
			\draw[
			->,>=stealth,
			draw=red!75,
			line width=.5pt,
			shorten <=1.5pt,
			shorten >=3pt
			] (\from)--(\to);
		}
		\draw[
			->,>=stealth,
			draw=blue!75,
			line width=.5pt,
			shorten <=1.5pt,
			shorten >=3pt
		] (re)--(sm);
		
		\foreach \point in {sa,sb,sc,sd,se,sf,sg,sh,sk,sl,sm,sn,so,sp,sq,sr,st,ra,rb,rc,rd,rp,rq,rr,rm,re,rs,ru,rv,rw,rh,ri,rj,rk,rn,rl,rt,rz} \node[vertex] at (\point) {};
		\foreach \point in {oneA,oneB,oneC,oneD,oneE,oneF} \node[leaf] at (\point) {$1$};
		\foreach \point in {zeroA,zeroB,zeroC,zeroD,zeroE,zeroF,zeroG,zeroH,zeroI} \node[leaf] at (\point) {$0$};
		\node[component] at (rootC) {$C$};
	}
	\caption{
    \looseness=-1
    Left: An inclusion-minimal linked cut~$F$ of size seven (red) and a tree of red and green edges joining the 1-side to the 0-leaves and the component~$C$.
	Right: An orientation given by~\Cref{lem:hw-rooting-component-cut}.}
	\label{fig:hw-linked-rooting-cut}
\end{figure}

\ifShort
\else
\begin{proof}
	The forward implication follows as in~\Cref{lem:hw-no-rooting-component}: a single gain requires the set of 1-vertices to be connected.
	
	For the converse, replace~$C$ by a new leaf~$r$ attached at the other endpoint of the bridge, and denote the resulting proper graph by~$\widehat G$.
	We initially orient~$\widehat G$ with~$r$ as a state-0 source and later replace~$r$ by an orientation of~$C$.
	Since~$C$ contains no original leaf and~$R_{X_1}(F)$ avoids~$C$, this replacement preserves~$F$ and the relevant terminal separations.
	Contract~$R_{X_1}(F)$ to one vertex~$z$ in~$\widehat G$.
	Recall that $F$ is a minimum $\{z\}$--$(X_0\cup\{r\})$ edge cut of size~$|F|$.
	We apply the max-flow/min-cut argument which yields~$|F|$ edge-disjoint paths from~$z$ to distinct leaves of~$X_0\cup\{r\}$, and each edge of~$F$ starts one of these paths.
	The paths are internally vertex-disjoint because every vertex other than~$z$ has degree at most~$3$ and their terminal leaves are distinct.
	Their union is therefore a star with subdivisions; extend this star to a tree that contains every 0-leaf and~$r$.
	See \Cref{fig:hw-linked-rooting-cut} for an example.
	
	This operation can be done in~$\Oh(n)$ time by growing a spanning tree.
	Call the resulting tree~$T$ and orient it away from~$r$.
	Exactly one edge~$e_r\in F$ lies on the $r$--$z$ path in~$T$; it is directed into~$z$, while every other edge of~$F$ is directed away from~$z$.
	Orient the 1-region as in the proof of~\Cref{lem:hw-no-rooting-component}: keep an artificial leaf for every edge of~$F$ and take the leaf corresponding to~$e_r$ as its source.
	The auxiliary 1-region is proper by the minimality of~$F$ and since a leafless piece separated from all its leaves would give another root-forcing component of~$G$.
	Replace~$z$ in~$T$ by this oriented 1-region and its boundary arcs.
	The resulting partial orientation of~$\widehat G$ is acyclic, contains every leaf, and has~$r$ as its only source; the internal vertices already present have positive indegree and outdegree.
	Apply~\Cref{lem:hw-rooted-partial-extension} to~$\widehat G$ and this partial orientation.
	Finally, replace~$r$ by an orientation rooted inside~$C$ whose bridge points out of~$C$, as guaranteed by~\Cref{lem:hw-bwz-rooted-orientation}, and give all of~$C$ state~$0$.
	Then~$e_r$ is the unique gain and the other~$|F|-1$ boundary edges are losses.
	A direct augmenting-path max-flow algorithm performs at most~$|F|$ augmentations, each taking~$\Oh(n)$ time because~$\widehat G$ has~$\Oh(n)$ edges.
	All subsequent constructions take~$\Oh(n)$ time, giving the claimed~$\Oh(|F| \cdot n)$ bound.
\end{proof}
\fi

\subsection{Important edge separators}
\label{subsec:hw-important-separators}

Unfortunately, there may be too many cuts of size at most~$\ell+1$ for us to enumerate and check all of them.
But luckily, many of these cuts are redundant for our purpose.

\looseness=-1
We recall the separator terminology used by the algorithm.
For an in-depth treatment, we refer the reader to~\cite[Section~8]{CyganEtAl2015}.
A separator~$F$ \emph{dominates} a separator~$F'$ if~$R_A(F) \supsetneq R_A(F')$.
An inclusion-minimal $A$--$B$ separator~$F$ is \emph{important} if any $A$--$B$ separator~$F'$ that dominates~$F$ contains more edges; see~\Cref{fig:important-separators}.
Thus for an important separator, we can only strictly enlarge the set of reachable vertices when having more edges in the cut set.
Every non-important separator is dominated by an important separator of no larger size, obtained by repeatedly replacing it with a separator with a strictly larger reachable set and then deleting redundant edges.

\begin{figure}[t]
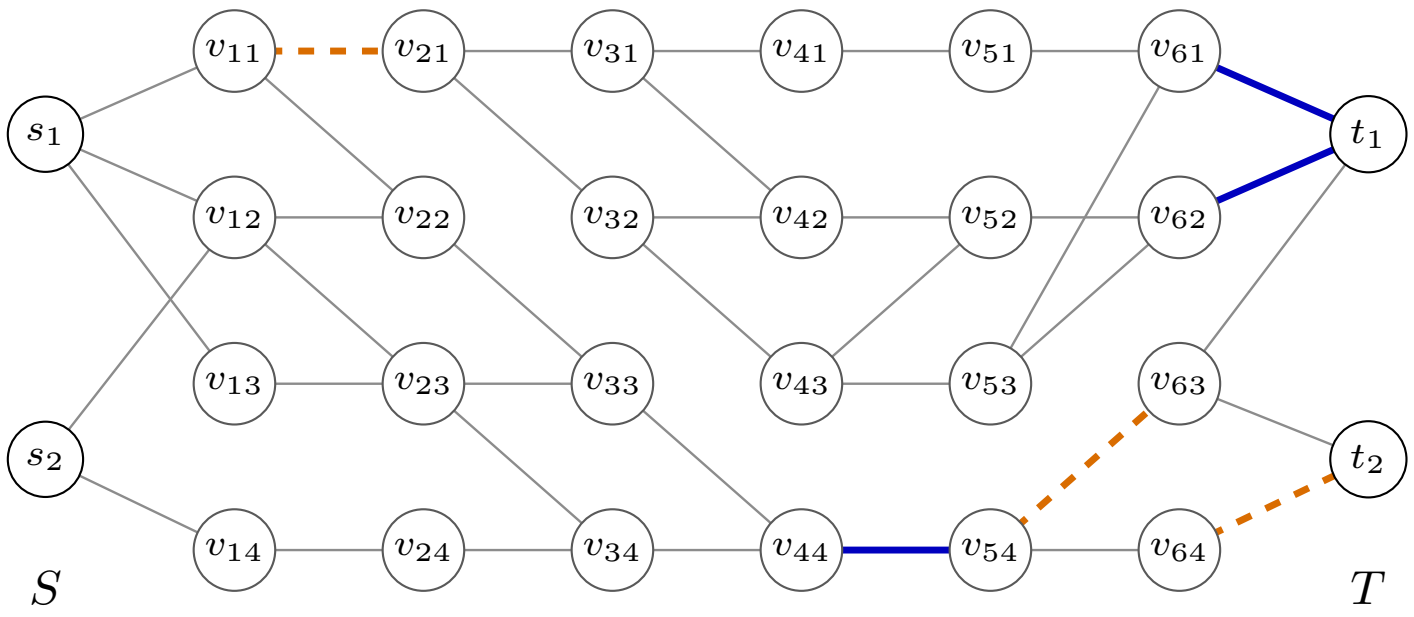

	\centering
	\tikz[
		scale=1,
		every node/.style={scale=1},
		x=1cm,y=1cm,
		base/.style={draw=black!45,line width=0.45pt},
		cutA/.style={draw=blue!75!black,line width=1.3pt},
		cutB/.style={draw=orange!85!black,dashed,line width=1.3pt},
		vertex/.style={draw=black!65,fill=white,text=black,circle,inner sep=1.3pt,font=\scriptsize},
		terminal/.style={draw=black,fill=white,text=black,circle,inner sep=2pt,font=\scriptsize}
		]{
			\foreach \i in {1,...,6} {
				\foreach \j in {1,...,4} {
					\pgfmathsetmacro{\figx}{1.25*\i}
					\pgfmathsetmacro{\figy}{2.65-1.1*\j}
					\coordinate (v\i\j) at (\figx,\figy);
				}
			}
			\coordinate (s1) at (0,1);
			\coordinate (s2) at (0,-1.15);
			\coordinate (t1) at (8.75,1);
			\coordinate (t2) at (8.75,-1.15);
			\foreach \j in {1,2,3} \draw[base] (s1)--(v1\j);
			\draw[base] (s2)--(v14);
			\draw[base] (s2)--(v12);
			\draw[cutB] (v11)--(v21);
			\draw[base] (v11)--(v22);
			\draw[base] (v12)--(v22);
			\draw[base] (v12)--(v23);
			\draw[base] (v13)--(v23);
			\draw[base] (v14)--(v24);
			\draw[base] (v21)--(v31);
			\draw[base] (v21)--(v32);
			\draw[base] (v22)--(v33);
			\draw[base] (v23)--(v33);
			\draw[base] (v23)--(v34);
			\draw[base] (v24)--(v34);
			\draw[base] (v31)--(v41);
			\draw[base] (v31)--(v42);
			\draw[base] (v32)--(v42);
			\draw[base] (v32)--(v43);
			\draw[base] (v33)--(v44);
			\draw[base] (v34)--(v44);
			\draw[base] (v41)--(v51);
			\draw[base] (v42)--(v52);
			\draw[base] (v43)--(v52);
			\draw[base] (v43)--(v53);
			\draw[cutA] (v44)--(v54);
			\draw[base] (v51)--(v61);
			\draw[base] (v52)--(v62);
			\draw[base] (v53)--(v61);
			\draw[base] (v53)--(v62);
			\draw[cutB] (v54)--(v63);
			\draw[base] (v54)--(v64);
			\draw[cutA] (v61)--(t1);
			\draw[cutA] (v62)--(t1);
			\draw[base] (v63)--(t1);
			\draw[base] (v63)--(t2);
			\draw[cutB] (v64)--(t2);
			\foreach \i in {1,...,6} {
				\foreach \j in {1,...,4} {
					\node[vertex] at (v\i\j) {$v_{\i\j}$};
				}
			}
			\node[terminal] at (s1) {$s_1$};
			\node[terminal] at (s2) {$s_2$};
			\node[terminal] at (t1) {$t_1$};
			\node[terminal] at (t2) {$t_2$};
			\node[text=black,font=\small] at (0,-2) {$S$};
			\node[text=black,font=\small] at (8.75,-2) {$T$};
	}
	\caption{Three important $S$--$T$ edge separators of size at most~3, for $S=\{s_1,s_2\}$ and $T=\{t_1,t_2\}$: the edges~$\{v_{11},v_{21}\}$ and~$\{v_{44},v_{54}\}$ form a separator of size~2, and the blue and orange triples form an important separator of size~3, each. There are no further important separators of size at most~3.}
	\label{fig:important-separators}
\end{figure}

The usefulness of important separators comes from the following standard bound~\cite{Marx2006}.

\begin{theorem}[\cite{Marx2006}]
	\label{thm:hw-important-separator-enumeration}
	For each graph~$G$ and each pair of disjoint sets~$A$ and~$B$ and an integer~$p$, there are at most~$4^p$ important \mbox{$A$--$B$} edge separators of size at most~$p$.
	They can be enumerated in time~$\Oh\bigl(4^p p \cdot (|V(G)|+|E(G)|)\bigr)$.
\end{theorem}

The next observation explains why important separators suffice for our purpose.

\begin{lemma}
	\label{lem:hw-domination-preserves-connectivity}
	Let~$S \supseteq X_1$ be a connected vertex set and let~$B \supseteq X_0$ be a vertex set disjoint from~$S$.
	Suppose that~$F:=\delta_G(S)$ is an inclusion-minimal $X_1$--$B$ separator.
	If an $X_1$--$B$ separator~$F'$ dominates~$F$, then~$G[R_{X_1}(F')]$ is connected.
\end{lemma}

\begin{proof}
	Since~$F$ is inclusion-minimal and $S$ is connected, we have $R_{X_1}(F)=S$.
	Because~$F'$ dominates~$F$, we have $S\subseteq R_{X_1}(F')$.
	Every vertex of $R_{X_1}(F')$ has in~$G-F'$ a path to some~1-leaf.
	Consequently, every vertex of $R_{X_1}(F')$ is connected to~$S$ inside the induced graph on~$R_{X_1}(F')$.
\end{proof}

\subsection{Putting everything together}
\label{subsec:hw-single-gain-algorithm}

We use the following algorithm to find labelled orientations.

\looseness=-1
If the input graph~$G$ has more than one root-forcing component, then there is no orientation of~$G$ at all~\cite{BulteauWellerZhang2023}.
If there is exactly one such component~$C$, then let~$v$ be the endpoint in~$C$ of its unique incident bridge and set~$Q := \{v\}$.
If there is no such component, let~$Q$ be empty.

Enumerate all important $X_1$--$(X_0 \cup Q)$ edge separators of size at most~$\ell+1$.
For each separator~$F$ in this list, compute~$R:=R_{X_1}(F)$.
If $G[R]$ is connected, then return the labelled orientation given by~\Cref{lem:hw-no-rooting-component,lem:hw-rooting-component-cut}.

\begin{theorem}
	\label{thm:hw-single-gain-fpt}
	Instances~$(G,\chi,\ell)$ of \textsc{One-Gain $\mathsf{hard}$--$\mathsf{hard}$-Parsimony Orientation} can be solved in time~$\Oh(4^\ell\ell\cdot n)$, where~$n$ is the number of vertices in~$G$.
    A corresponding orientation and extension can be constructed within the same time bound.
\end{theorem}

\begin{proof}
	\proofpara{Correctness}
	We first show that if the algorithm accepts, then there is an orientation of~$G$ and an extension with a single hardwired gain and~$\ell$ hardwired losses.
	Then we show that if~$(G,\chi,\ell)$ is a \yes-instance of \textsc{One-Gain $\mathsf{hard}$--$\mathsf{hard}$-Parsimony Orientation}, then the algorithm accepts.
	
	Suppose first \ml{replace with a sketch if space is needed?  the running time is especially straightforward} that the algorithm accepts an important separator~$F$ and let~$S:=R_{X_1}(F)$.
	Because~$F$ is inclusion-minimal, $F=\delta_G(S)$ and~$|F|\leq \ell+1$.
	If~$Q=\varnothing$, there is an orientation with one gain and at most~$\ell$ losses by \Cref{lem:hw-no-rooting-component}.
	Otherwise~$Q=\{v\}$, where~$v$ is the attachment vertex of the root-forcing component, so $S$ avoids the entire component~$C$, because~$S$ is connected and does not contain~$v$.
	Finally, $F$ is linked, because if a smaller cut separated~$S$ from~$X_0\cup Q$, its reachable side would strictly contain~$S$ and give an $X_1$--$(X_0\cup Q)$ separator of size less than~$|F|$, contradicting the fact that $F$ is important.
	Hence, there is a labelled orientation with at most~$\ell$ losses by~\Cref{lem:hw-rooting-component-cut}.
	
	Conversely, let a feasible labelled orientation be given, and let~$S$ be the set of state-1 vertices.
	With one gain,~$G[S]$ is connected, contains all 1-leaves, avoids all 0-leaves, and has at most~$\ell+1$ boundary edges.
	If a root-forcing component exists, it contains the root and may be labelled entirely~$0$ without increasing the number of losses: if the gain lies inside it, recolour the component~$0$ and move that gain to its outgoing bridge.
	Thus~$S$ avoids~$Q$ in either case.
	Every component of~$G-S$ contains a vertex of~$Q$, otherwise the acyclic orientation would have a sink inside a leafless state-0 component, since leaving that component requires a second gain.
	Consequently,~$\delta_G(S)$ is an inclusion-minimal $X_1$--$(X_0\cup Q)$ separator of size at most~$\ell+1$.
	It is dominated by an important separator~$F'$ of no larger size, and~\Cref{lem:hw-domination-preserves-connectivity} shows that~$G[R_{X_1}(F')]$ remains connected, with~$X_0\cup Q$ as the terminal set.
	The algorithm enumerates and accepts~$F'$.
	
	\proofpara{Running time}
	The bridge-block decomposition and any root-forcing components can be found in~$\Oh(n)$ time.
	Since~$G$ has maximum degree~3, $|E(G)|=\Oh(n)$.
	The enumeration takes~$\Oh(4^{\ell+1} (\ell+1) n) = \Oh(4^\ell\ell n)$ time, and the connectivity tests for at most~$4^{\ell+1}$ separators take~$\Oh(4^\ell n)$ time in total.
	Once a separator is accepted,~\Cref{lem:hw-no-rooting-component} constructs the orientation in~$\Oh(n)$ time if~$Q=\varnothing$, and~\Cref{lem:hw-rooting-component-cut} does so in~$\Oh(\ell \cdot n)$ time otherwise.
\end{proof}


\section{Hard- and Softwired Orientation is FPT in the level}

In this section, we show that \textsc{One-Gain $W_1$--$W_2$-Parsimony Orientation} is fixed-parameter tractable in the level for any combination~$W_1,W_2 \in \{ \mathsf{hard},\mathsf{soft} \}$.
The \emph{level} of $G$ is the maximum, over all components of $G$, of the minimum number of edges whose removal turns that component into a tree.
The level parameter is relevant in phylogenetics as it bounds the local complexity that the network can have.

Let~$G$ be an undirected binary level-$k$-network, with leaf labelling $\chi$.
Let~$G$ have~$n$ vertices; then~$G$ has~$\Oh(n)$ edges. 
We guess\footnote{Whenever we guess a structure, we actually iterate over all options.} the root-edge $e_r$ and where the gain occurs.
We note that if we consider hardwired gains, then the gain occurs on an edge if we consider softwired gains, then the gain occurs on a vertex.
In any case, there are~$\Oh(n^2)$ combinations to consider.
Consider the \emph{block-graph}~$B_G$ of $G$, which is the graph obtained after contracting every component to a single vertex. 
It is well-known that~$B_G$ is a tree.
The location of the root edge $e_r$ allows us to orient~$B_G$, with the component that contains $e_r$ as the root. If $e_r$ is a cut-edge, then we define the root of that tree as a subdivision vertex added on $e_r$.
We have to explain how to find the minimum number of losses that are possible per blob.
We can then do dynamic programming on~$B_G$ to find an optimal global solution.

\subparagraph*{Restricting to blobs.}
So, let $C$ be a component of $G$.
We say that a leaf of $G$ \emph{descends from} $C$ if the leaf is in a component that descends from $C$ in the rooted block-graph.
If all leaves of $G$ that descend from $C$ are labelled $0$, then all vertices of $C$ can be labelled $0$.
The analogous statement holds if all such leaves are labelled $1$, rejecting the guessed gain in both cases if needed, as there exists one that is at least as good.
Moreover, if the guessed gain is not in $C$, but in a component that is not above $C$, then all vertices of $C$ must be labelled~$0$.
In all these cases, all labels of $C$ are the same, and we can orient $C$ with~\Cref{lem:hw-bwz-rooted-orientation}.
We may thus assume that the leaves that descend from $C$ have mixed labels, and that the guessed gain is in $C$ or in a component above $C$.

Define the blob corresponding to $C$, denoted $B$, as the subgraph consisting of all vertices and edges of $C$, plus all the cut-edges with exactly one end in $C$, including the vertices of such edges.
Given such a blob $B$, we can infer the label of each of its leaves.
One leaf is incident to a cut-edge coming from the parent component of $C$ in the block-graph.
For such a leaf, it must have label $0$ if the gain edge or vertex is in $C$, otherwise the guessed gain is above $C$ by assumption, and that leaf must be a $1$ since $C$ has descending leaves labelled $1$ by assumption, and the guessed gain must transmit a $1$ through $C$.
As for other leaves~$v$ of~$B$, notice that $v$ can correspond to a leaf of~$G$ or a component~$C'$ in the block-graph that is a child of $C$.
If~$C'$ has a descending leaf labelled $1$, then $v$ must be labelled $1$, as we would otherwise need to have another gain towards that $1$.
If~$C'$ has only $0$-leaf descendants, then~$v$ can be labelled $0$.  
This reduces the problem to finding an orientation of $B$, whose leaves are labelled, with the minimum parsimony cost. 

\subparagraph*{Computation on generators.}
The undirected generator $\Gamma$ of $B$ is obtained from~$B$ by deleting every non-root leaf and suppressing its parent; see~\Cref{fig:level-algo}.  
We refrain from suppressing the root of $G$ or the~$\Oh(1)$ vertices around the guessed gain.
Edges of the generator $\Gamma$ are called \emph{sides} of $\Gamma$.
Note that each side $e=\{u,v\}$ corresponds to a path $\pi(e)$ in $B$; in the case of parallel edges, each side corresponds to a distinct path.
The undirected generator $\Gamma$ of binary level-$k$-networks has $2k-2$ vertices and~$3k-3$ edges~\cite{schestag2026orienting}.
This compressed version of $B$ therefore allows us to make guesses on how to compute the number of losses based on $\Gamma$.
We proceed as follows.

Guess a spanning tree~$T$ of $\Gamma$.
There are~$\Oh(16/3^k)$ spanning trees if~$B$ has level~$k$~\cite{schestag2026orienting}.
Because we know the root, this spanning tree is directed.
By the definition of the level parameter, exactly~$k$ sides of~$\Gamma$ are not contained in~$T$.
Let~$E_H$ be the set of these edges.

\looseness=-1
Guess the label~$\tau$ for every vertex of $\Gamma$.
We demand that whenever a vertex of~$\Gamma$ is labelled~1, then its parent in~$T$ is also labelled~1; except for the guessed gain.
We further demand that the state~1 is transferred over the spanning tree, as otherwise there is a better guess for the spanning tree; we thus ignore the current consideration of spanning tree and labelling.

\looseness=-1
For each side $e=\{u,v\} \in E_H$, guess one of the three options: (1) orient all edges in~$\pi(e)$ towards $v$; (2) orient all edges in~$\pi(e)$ towards $u$; or (3) create a reticulation within the side.

\looseness=-1
We produce an orientation and a labelling of $B$ as follows.
The cut-edge from the parent component of $C$ is oriented towards $B$, and other leaf edges are oriented away from $B$.
It remains to find the vertex on which to reticulate a side optimally and to compute the overall loss.

On a side~$e = \{u,v\} \in E(T)$, we can easily compute the minimum number of losses based on the labelling of~$u$ and~$v$.
In particular, we have that all internal vertices have label~$1$ if~$\tau(u)=\tau(v)=1$.
Likewise, this minimum is easy to compute for sides~$e = \{u,v\} \in E_H$ that are supposed to be directed towards~$u$ or~$v$.
We note that if we consider softwired gains, then not all internal vertices have to be labelled~$1$ if~$\tau(u)=\tau(v)=1$, because the endpoint receives the state from its parent in~$T$.
Then, for each side $\{u,v\} \in E_H$, do as follows.

We must choose an interior vertex $w$ of $\pi(\{u,v\})$ to be a reticulation.
For each possible~$w$, we orient the $u-w$ and the $v-w$ subpaths towards $w$.
If this creates a gain, the choice is rejected.
Otherwise, we label the vertices in $\pi(\{u,v\})$ so as to minimize the number of losses, subject to the label guesses, using dynamic programming.
Among all possible reticulations~$w$, we choose the one that minimizes the losses.

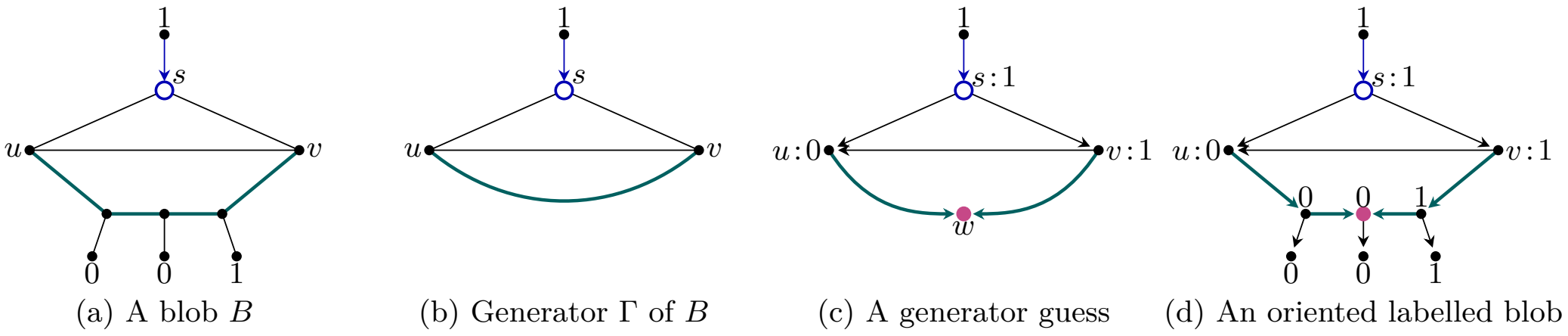
\begin{figure}[t]
\centering
\resizebox{\linewidth}{!}{%
\begin{tikzpicture}[x=1cm,y=1cm,font=\small,line cap=round,line join=round,
 dot/.style={circle,fill=black,inner sep=0pt,minimum size=3pt},
 entry/.style={circle,draw=blue!70!black,fill=white,line width=.8pt,inner sep=0pt,minimum size=5pt},
 ret/.style={circle,draw=magenta!80!black,fill=magenta!80!black,inner sep=0pt,minimum size=4pt},
 side/.style={draw=teal!75!black,line width=1pt},
 arr/.style={-{Stealth[length=3.4pt,width=3.4pt]},shorten >=2.7pt},
 lab/.style={inner sep=2pt}]
\foreach \offset/\panel in {0/1,4.15/2,8.30/3,12.45/4}{
\begin{scope}[shift={(\offset,0)}]
 \coordinate (u) at (.25,0);
 \coordinate (v) at (3.05,0);
 \coordinate (s) at (1.65,.62);
 \coordinate (parent) at (1.65,1.20);
 \coordinate (p) at (1.05,-.66);
 \coordinate (w) at (1.65,-.66);
 \coordinate (q) at (2.25,-.66);
 \coordinate (l0) at (.90,-1.10);
 \coordinate (lm) at (1.65,-1.10);
 \coordinate (l1) at (2.40,-1.10);
 \draw[arr,blue!70!black] (parent)--(s);
 \node[dot] at (parent) {};
 \node[lab,above] at (parent) {$1$};
 \ifnum\panel<3
  \draw (s)--(u)--(v)--(s);
 \else
  \draw[arr] (s)--(u);
  \draw[arr] (s)--(v);
  \draw[arr] (v)--(u);
 \fi
 \ifnum\panel=1
  \draw[side] (u)--(p)--(w)--(q)--(v);
  \draw (p)--(l0);
  \draw (w)--(lm);
  \draw (q)--(l1);
  \foreach \z in {p,w,q,l0,lm,l1} \node[dot] at (\z) {};
  \node[lab,below] at (l0) {$0$};
  \node[lab,below] at (lm) {$0$};
  \node[lab,below] at (l1) {$1$};
  \node at (1.65,-1.70) {(a) A blob $B$};
 \fi
 \ifnum\panel=2
  \draw[side] (u) to[out=-40,in=-140] (v);
  \node at (1.65,-1.70) {(b) Generator $\Gamma$ of~$B$};
 \fi
 \ifnum\panel=3
  \draw[side,arr] (u) .. controls (.65,-.62) and (1.10,-.66) .. (w);
  \draw[side,arr] (v) .. controls (2.65,-.62) and (2.20,-.66) .. (w);
  \node[ret] at (w) {};
  \node[lab,below] at (w) {$w$};
  \node at (1.65,-1.70) {(c) A generator guess};
 \fi
 \ifnum\panel=4
  \draw[side,arr] (u)--(p);
  \draw[side,arr] (p)--(w);
  \draw[side,arr] (v)--(q);
  \draw[side,arr] (q)--(w);
  \draw[arr] (p)--(l0);
  \draw[arr] (w)--(lm);
  \draw[arr] (q)--(l1);
  \foreach \z in {p,q,l0,lm,l1} \node[dot] at (\z) {};
  \node[ret] at (w) {};
  \node[lab,above] at (p) {$0$};
  \node[lab,above] at (w) {$0$};
  \node[lab,above] at (q) {$1$};
  \node[lab,below] at (l0) {$0$};
  \node[lab,below] at (lm) {$0$};
  \node[lab,below] at (l1) {$1$};
  \node at (1.65,-1.70) {(d) An oriented labelled blob};
 \fi
 \node[dot] at (u) {};
 \node[dot] at (v) {};
 \node[entry] at (s) {};
 \ifnum\panel<3
  \node[lab,left] at (u) {$u$};
  \node[lab,right] at (v) {$v$};
  \node[lab,right,yshift=4pt] at (s) {$s$};
 \else
  \node[lab,left] at (u) {$u\!:\!0$};
  \node[lab,right] at (v) {$v\!:\!1$};
  \node[lab,right,yshift=4pt] at (s) {$s\!:\!1$};
 \fi
\end{scope}
}
\end{tikzpicture}
}
\caption{An illustration of the guessing procedure: (a)~A blob~$B$, (b)~Its generator~$\Gamma$, (c)~We guess that the longer side has a reticulation, which, while optimizing, happens to become the parent of the middle leaf, (d)~The resulting oriented labelled blob with~$1$ softwired loss/$3$ hardwired losses.}
\label{fig:level-algo}
\end{figure}

At any point, if a guess creates a directed cycle, contradicts the chosen placement of the root or gain, or contradicts the definition of a directed network, we reject the guess.
For each non-rejected guess, we compute the number of losses and retain the one of minimum cost.
This approach tries every possibility and consequently must, at some point, enumerate a most parsimonious labelling for $B$.

There are $\Oh(n^2)$ possible guesses for the root and the gain.
For each component there are
\begin{itemize}
	\item $\Oh(16/3^k)$ possible guesses for the spanning tree~$T$~\cite{schestag2026orienting},
	\item $\Oh(2^{2k})=\Oh(4^k)$ possible guesses for the labelling~$\tau$,
	\item $\Oh(3^k)$ possible guesses for orienting the sides that are not in~$T$.
\end{itemize}
Once these choices are fixed, we can compute the optimal orientation and the number of losses in~$B$ in~$\Oh(kn)$ time.
Since we have to run this algorithm for every component, we can use the known relation $\Oh(\sum_{\text{all blobs}} k) = \Oh(n)$.
The final dynamic programming approach over the block-graph gives another additive~$\Oh(n^2)$ term.
This gives the overall running time.

\begin{theorem}
	\label{thm:FPT-level-2}
    On level-$k$-networks~$G$, \textsc{One-Gain $W_1$--$W_2$-Parsimony Orientation} can be solved in time~$\Oh(64^k\cdot n^4)$, $n:=|V(G)|$, for each combination of $W_1,W_2 \in \{ \mathsf{hard},\mathsf{soft} \}$.
\end{theorem}



\section{Discussion}
\label{sec:discussion}
We introduced parsimony orientation as a criterion for directing undirected phylogenetic networks and studied its computational complexity under a single-gain assumption.
All four combinations of hardwired and softwired gains and losses are \NP-hard.
For hardwired gains and losses, we obtained a fixed-parameter algorithm in the number of losses.
We further established fixed-parameter tractability in the network level for all variants.

We would like to see further investigation in this direction and especially would like to see the following questions answered.
\todos{Add a practical question :)}
Which variants remain \NP-hard when exactly two leaves have label~$1$?
This question complements our result that many variants are \NP-hard even when exactly one leaf has label~0.
Furthermore, we wonder which biologically relevant settings allow multiple gains, and can our algorithmic approaches be extended to these settings?

\newpage
\pagestyle{empty}
\bibliography{references}
\bibliographystyle{plainurl}

\end{document}